\documentclass[12pt]{article}
\usepackage[margin=1in]{geometry}
\usepackage{amsmath,amssymb,amsthm}
\usepackage{xcolor}
\usepackage{natbib}
\usepackage{enumitem}
\usepackage{booktabs,array}
\usepackage[T1]{fontenc}
\usepackage{microtype}
\usepackage{setspace}
\usepackage{pgfplots}
\pgfplotsset{compat=1.17}
\usepackage[hypertexnames=false,colorlinks=true,linkcolor=blue!60!black,citecolor=blue!60!black,urlcolor=blue!60!black]{hyperref}
\newtheorem{theorem}{Theorem}
\newtheorem{proposition}{Proposition}
\newtheorem{lemma}{Lemma}

\theoremstyle{definition}
\newtheorem{example}{Example}
\theoremstyle{remark}

\newcommand{\E}{\mathbb{E}}
\newcommand{\PP}{\mathbb{P}}
\newcommand{\R}{\mathbb{R}}

\newcommand{\calM}{\mathcal{M}}
\newcommand{\calS}{\mathcal{S}}
\newcommand{\calP}{\mathcal{P}}

\newcommand{\vbar}{\bar{v}}

\title{\vspace{5mm}
Vertical Assignment with Costly Verification\thanks{Gaoji Hu thanks the National Natural Science Foundation of China (No. 72622016, No. 72473087 and No. 72394391) for financial support. Yingkai Li thanks NUS Start-up Grant for Financial Support. This paper is developed with the assistance of ChatGPT.}
}
\author{
Gaoji Hu\thanks{School of Economics, Shanghai University of Finance and Economics. Email: hu.gaoji@gmail.com} 
\and 
Yingkai Li\thanks{Department of Economics, National University of Singapore. Email: yk.li@nus.edu.sg}
}
\date{}

\begin{document}
\maketitle

\vspace{8mm}
\begin{abstract}
A principal assigns items of different qualities to agents whose values are private and costly to verify. We characterize optimal assignment and checking rules using agent-specific mean-preserving scores. With heterogeneous qualities, optimality can require a lottery between agents with different reports, and requiring ex post incentive compatibility (EPIC) can reduce welfare relative to Bayesian incentives (BIC). For i.i.d.~binary values and a common checking cost, we give an explicit optimal mechanism for every quality vector. Improving basic quality can raise or lower expected checks, and expanding basic coverage can first raise and then lower them.

\bigskip


\bigskip

\end{abstract}

\newpage

\section{Introduction}

A public housing authority wants scarce apartments to reach families in greatest need. A research agency wants its grants to support the most promising projects. In both settings, applicants know more than the institution about what matters for its decision: A family knows how urgent its housing need is, and a researcher knows more than a grant committee about her project's prospects. Applicants may overstate their claims when doing so improves their chances, yet verifying those claims is costly.\footnote{The New York City Housing Authority gives priority to families living in overcrowded conditions and verifies applicants' housing priority at an eligibility interview (see \url{https://www.nyc.gov/site/nycha/eligibility/public-housing-what-to-expect.page}). The U.S. National Science Foundation, like many other research funding agencies, relies on expert reviewers to assess the scientific promise of proposed projects.} The institution must decide both how to allocate its resources and whose claims to verify.

Consider a housing authority with renovated apartments, basic apartments, and too few apartments for all applicants. Even if every family prefers a renovated apartment, families can have different reasons to exaggerate their need. For one family, a stronger claim may secure a basic apartment when it would otherwise receive none. For another, it may secure a renovated apartment when it would otherwise receive a basic one. How the authority assigns basic apartments thus affects what families stand to gain from exaggerating. How should it assign the two kinds of apartments, and which recipients should it check? Once the optimal rules are available, the authority can evaluate policy interventions such as improving its basic apartments or making more of them available.

We study these problems through the lens of mechanism design. A principal assigns indivisible items of vertically different qualities to agents without using monetary transfers. Each agent can receive at most one item and privately knows his value per unit of quality. All agents prefer higher-quality items, and efficient assignment gives the highest-quality items to the highest-value agents. As in \citet{BDL2014}, the principal can check an agent's report at a cost and withhold the item intended for him if the report is false. She chooses the assignment and checking rules to maximize expected allocative surplus net of checking costs.

Our first result characterizes optimal assignment and checking rules using agent-specific scoring of values (Theorem~\ref{thm:dual}). Consider assigning an item to an applicant. If the principal checks his report, she values the assignment at the item's quality times his reported value, less the checking cost. If she leaves the report unchecked, she uses its score instead of the reported value, without deducting the checking cost. With suitable scores, an optimal mechanism uses the higher of the two weights for each applicant–item pair and matches items to applicants to maximize the total weight. Comparing the two options also explains why the same report can warrant a check for a high-quality item and go unchecked for a low-quality one: When the reported value exceeds its score (both per unit of quality), the gain from checking grows with the item's quality, while the cost stays fixed.

Our characterization shows how assigning vertically differentiated items differs from allocating a single object as in \citet{BDL2014}. In their model, a deterministic assignment can be optimal, 
an agent's probability of being checked is weakly increasing in his report under the optimal mechanism, 
and the principal can achieve the same welfare under ex post and Bayesian incentive compatibility. In our Example~\ref{ex:three-values}, where a premium item and a basic item are allocated among three agents, the principal assigns the premium item to an agent with the highest report but gives the basic item to a low report ahead of a middle report with positive probability. 
%This chance of receiving the basic item reduces a low-value agent's gain from claiming a middle value. 
Even when the principal can treat agents asymmetrically, every optimal mechanism in the example must sometimes use a lottery between these two reports and exhibit non-monotone checking probability  (Proposition~\ref{prop:distortion}). The same example shows what the principal gains from Bayesian incentives. When truthful reporting need only be optimal on average over the other agents' values, the principal gives the basic item to the middle report more often than in the optimal ex post incentive compatible mechanism. The resulting gain in allocative surplus exceeds the additional checking cost, so Bayesian incentive compatibility yields strictly higher welfare (Proposition~\ref{thm:expost-gap}). %With only two distinct qualities, an optimal Bayesian mechanism can always satisfy ex post incentive compatibility. A third quality can create a strict welfare gap even when every Bayesian optimum assigns efficiently.

For i.i.d.~binary values and a common checking cost, the characterization yields an explicit optimal mechanism for every quality vector (Theorem~\ref{thm:binary}). Call the two values high and low. When checking is inexpensive, the principal assigns items efficiently and checks high-report recipients in descending order of item quality. Each check costs the same, but an agent who exaggerates by misreporting a high value has more to lose if the claim targets a better item. At intermediate costs, the principal can retain priority for high reports on the best items and check those recipients. For the remaining items, she uses a lottery between efficient assignment and uniform random assignment, giving low reports enough access to sustain truthful reporting without further checks. When checking is sufficiently costly, she assigns all items uniformly without checks.

With premium items, basic items, and zero-quality items representing exclusion, the binary-value solution explains why improving basic provision can lead to more or fewer costly checks. If a high report is more likely than a low report to receive a basic item under efficient assignment, improving basic quality widens the gap in expected quality between the two reports, and the optimal mechanism (which is not necessarily efficient) uses weakly more checks. If a low report is more likely to receive a basic item, improving basic quality narrows the gap, and the optimal mechanism uses weakly fewer checks (Proposition~\ref{prop:scarcity}). The same logic applies when the principal expands basic coverage. The first additional basic item may go disproportionately to high-value agents who miss out on a premium item. Each successive addition is more likely than the last to reach a low-value agent, so expected checks can rise with the first additions and fall with later ones (Proposition~\ref{prop:coverage}). An improvement in the value distribution can also have a non-monotone effect on checks. As high values become more common, expected checks can rise within a regime and then fall when the principal stops checking recipients of basic or premium items (Proposition~\ref{prop:distribution}).

The rest of this section reviews the literature. Section~\ref{sec:model} presents the model. Section~\ref{sec:general} characterizes optimal mechanisms and studies lotteries and ex post incentives. Section~\ref{sec:binary-analysis} derives the optimal mechanism for binary values and studies how the quality vector and value distribution affect checks and welfare. Section~\ref{sec:conclusion} concludes. Appendices~\ref{app:general-results} and \ref{app:binary-results} contain proofs and omitted technical details. Computational %and approximation 
results are in Supplemental Appendix~\ref{sec:computation}.

\vspace{2mm}
\noindent
\textbf{Related literature.}\quad
Our paper builds on the single-object allocation model of \citet{BDL2014}. Two extensions are particularly close to ours. \citet{ChuaHuLiu2023} allow the principal to allocate several identical items with costly verification, while \citet{PereyraSilva2023} study items of different qualities when the principal observes a costless but imperfect signal of each agent's type. We bring heterogeneous items into the costly verification model, so the principal jointly chooses \textit{which item} each agent receives and whether to check his report. Related work studies limited punishments \citep{MylovanovZapechelnyuk2017,Li2020}, collective decisions \citep{ErlansonKleiner2020}, the joint use of costless signals and costly verification \citep{KattwinkelKnoepfle2023}, probabilistic verification \citep{BallKattwinkel2025}, capacity constrained verification \citep{ErlansonKleiner2026}, dynamic on-line allocation with costly verification \citep{EpitropouVohra2019}, and information design on top of allocation with costly verification \citep{ChenHuYang2025,HuYang2026}.

A broader literature studies how verification interacts with monetary transfers. Classical models of costly state verification jointly determine payments and audits \citep{Townsend1979,BorderSobel1987,MookherjeePng1989}, and \citet{Li2021} studies how a principal can use transfers, lotteries, and costly budget verification to allocate an indivisible good among financially constrained agents. In our setting, the principal can economize on verification through the assignment itself.

Our results on basic provision also relate to how public programs reach the people they aim to serve. What a program offers and what it requires of recipients can affect who takes up its benefits \citep{NicholsZeckhauser1982,BlackorbyDonaldson1988,BesleyCoate1992}. In public housing, giving applicants more choice can help them obtain apartments they prefer, but it can also change which households receive housing \citep{ArnostiShi2020}. \citet{Waldinger2021} documents this trade-off using data from Cambridge, Massachusetts. In a setting where the principal jointly designs allocation and verification rules, we study how the quality and coverage of basic items affect an applicant's incentive to claim greater need. %If a high report is more likely than a low report to receive a basic item under efficient assignment, improving basic quality widens the gap in expected quality between the two reports and can lead to more checks. If a low report is more likely to receive a basic item, the gap narrows and the optimal mechanism can use fewer checks.

%\paragraph{Organization.} 

\section{Model}\label{sec:model}

\subsection{Environment}

A principal allocates a set $O=\{1,\dots,n\}$ of indivisible items among a set $N=\{1,\dots,n\}$ of agents, where $n\ge 2$. Each agent can receive at most one item. Item $k\in O$ has quality $q_k$, with
\[
q_1\ge q_2\ge\cdots\ge q_n\ge 0 \quad \text{ and }\quad q_1>0 .
\]
In the example of public housing, 
%agents are agent households, items are dwellings, and 
quality measures common desirability. A zero-quality item represents exclusion, so allocating $m\le n$ positive-quality goods is represented by having $n-m$ zero-quality items.\footnote{The quality vector $q=(1,0,\dots,0)$ gives the single-object environment of \citet{BDL2014}; allowing several unit-quality items gives the homogeneous-unit environment studied by \citet{ChuaHuLiu2023}.} 
%We write $Q:=\sum_{k=1}^n q_k$ for total quality and refer to $k$ as the \emph{rank} of item $k$. 
An \emph{assignment} is a bijection $\mu:N\to O$, where $\mu(i)=k$ means that agent $i$ is assigned item $k$; let $\calM$ denote the set of assignments. There are no monetary transfers. 

Agent $i$ has a value $v_i\in V_i\subseteq[\underline v_i,\bar v_i]$, where $0<\underline v_i\le\bar v_i<\infty$. His utility from receiving item $k$ is $v_iq_k$. In the housing interpretation, $v_i$ measures need as the household's marginal benefit from housing quality. 
Values are drawn independently from distributions $F_i$ with supports $V_i$; write $V=\prod_i V_i$ and $F=\prod_i F_i$. Each agent privately observes his own value, while the principal can \emph{check} agent $i$ at cost $c_i>0$, perfectly revealing $v_i$. In the housing example, checking includes income and asset inspections, home and neighborhood visits, etc. Qualities, value distributions and checking costs are common knowledge.
%, and distributions and costs may differ across agents. 

The principal is a utilitarian planner who bears the checking costs. If assignment $\mu$ is implemented at value profile $v$ and the set $A\subseteq N$ of agents is checked, her payoff is
\[
\sum_{i\in N} v_i\, q_{\mu(i)}-\sum_{i\in A} c_i .
\]
Under complete information, checking is unnecessary and the principal assigns qualities efficiently. Specifically, if $v_{(1)}\ge\cdots\ge v_{(n)}$ are the ordered values, then assortative assignment is efficient and the first-best welfare is $\sum_{k=1}^n q_kv_{(k)}$.

\subsection{Mechanisms}
\label{sec:mech}

The principal commits to a mechanism which elicits information from agents and determines whom to check and who receives which item. The revelation principle and a reduction of checking policies justify the following representation \citep{BDL2014}; Appendix~\ref{app:mechanisms} provides the details and implementation.

A \emph{mechanism} is a pair $x=(x^0,x^1)$ of measurable functions $x^0,x^1:V\to[0,1]^{n\times n}$. At reported value profile $r\in V$, $x^0_{ik}(r)$ and $x^1_{ik}(r)$ are the joint probabilities of assigning item $k$ to agent $i$ without and with checking, respectively. These probabilities describe ``intended'' assignments before withholding for detected lies. Write $x_{ik}(r):=x^0_{ik}(r)+x^1_{ik}(r)$ for the total assignment probability. \textit{Feasibility} requires, for every $r\in V$,
\[
\sum_{k\in O}x_{ik}(r)=1\quad\text{for all }i\in N,\qquad
\sum_{i\in N}x_{ik}(r)=1\quad\text{for all }k\in O.
\]
In this mechanism, conditional on being assigned item $k$, agent $i$ is checked with probability $x^1_{ik}(r)/x_{ik}(r)$ whenever $x_{ik}(r)>0$. A detected liar's item is withheld. %; the other assignments remain unchanged.
Therefore, a mechanism $x$ determines both an allocation rule and a checking rule.

\subsection{Incentive compatibility and the principal's problem}

Assuming other agents report truthfully, define agent $i$'s interim \emph{total quality} and \emph{unchecked quality} at report $r_i\in V_i$ by
\[
T_i(r_i):=\E_{v_{-i}}\Big[\sum_k q_k x_{ik}(r_i,v_{-i})\Big],\qquad
B_i(r_i):=\E_{v_{-i}}\Big[\sum_k q_k x^0_{ik}(r_i,v_{-i})\Big].
\]
% Expectations are over opponents' values; $x^0$ and $x^1$ already incorporate the mechanism's lotteries.
An agent with value $v_i$ obtains expected utility $v_iT_i(v_i)$ from truthful reporting and $v_iB_i(r_i)$ from a misreport $r_i\ne v_i$, since a detected liar's item is withheld. Because $v_i>0$, Bayesian incentive compatibility is equivalent to
\begin{equation}\label{eq:BIC}
T_i(r_i)\ \ge\ B_i(r_i')\qquad\text{for all } i\in N \text{ and all } r_i,r_i'\in V_i. \tag{BIC}
\end{equation}
Under truthful reporting, the principal's expected payoff from a mechanism $x$ is
\begin{eqnarray*}
    W(x)&:=&\E_v\Big[\sum_{i\in N}\sum_{k=1}^n\big(q_k v_i\, x_{ik}(v)-c_i\, x^1_{ik}(v)\big)\Big].
\end{eqnarray*} 
The principal maximizes $W(x)$ over feasible mechanisms satisfying \eqref{eq:BIC}. Let $W^*$ denote the welfare attained by an optimal mechanism.

\section{Optimal mechanisms}\label{sec:general}

The intended assignments shape both allocative surplus and the incentive to misreport. Giving a better item to a higher-value agent raises social surplus, but this also makes exaggeration more attractive. The checking policy deters exaggerating reports by withholding a detected liar's item, at a cost to the principal. Our goal in this section is to determine how these forces shape an optimal mechanism.

We characterize optimal mechanisms in terms of report-independent guarantees of unchecked quality and mean-preserving scores of agent values, extending the characterization of \cite{BDL2014}. Unlike in the single-object environment, however, optimal mechanisms in our setting may require allocation lotteries and non-monotone checking rules. 
We further show that requiring ex post incentive compatibility can reduce welfare relative to Bayesian incentives. When closed-form solutions are difficult to derive, we develop methods for computing and approximating optimal mechanisms in Supplemental Appendix~\ref{sec:computation}.

\subsection{Characterization of optimal mechanisms}

We introduce a class of \emph{score-based matching mechanisms}. These mechanisms first evaluate unchecked assignments using scores and checked assignments using reported surplus net of checking costs, which together specify a weight for every agent-item pair. They then match agents to items to maximize the sum of these weights. The characterization below establishes the desirability of score-based matching mechanisms and identifies the optimal choices of scores.

For each agent $i$, let $s_i:V_i\to\R$ be a measurable, $F_i$-integrable score function that associates each value with a score. When agent $i$ reports $r_i$, the score $s_i(r_i)$ is the effective value per unit of quality used to evaluate an unchecked assignment to him. It can place more or less weight on a report than its face value, subject to preserving each agent's mean value:
\begin{equation}
\label{eq:score}
    \E[s_i(v_i)]=\E[v_i]\qquad\text{for all }i.
\end{equation}
Let $s=(s_1,\dots,s_n)$ denote a score profile and $\calS$ denote the set of profiles satisfying \eqref{eq:score}.

At reported value profile $r$, assigning item $k$ to agent $i$ without checking has effective value $q_ks_i(r_i)$, while assigning it with checking has effective value $q_kr_i-c_i$. The \textit{weight} of this agent-item match is the larger of the two:
\begin{equation}
\label{eq:weight}
 w_{ik}(r_i;s_i)=\max\{q_ks_i(r_i),\ q_kr_i-c_i\}.
\end{equation}
Given $s$, we consider the mechanism that chooses an assignment $\mu\in\calM$ at each $r$ to attain
\begin{equation}
    \label{eq:scoremax}
 \Phi(r;s)=\max_{\mu\in\calM}\sum_iw_{i\mu(i)}(r_i;s_i).
\end{equation}
For each chosen match, the agent is checked if the net-surplus term in \eqref{eq:weight} is larger and left unchecked if the score term is larger; either choice is allowed at equality. 
We refer to any assignment that solves (\ref{eq:scoremax}) together with its associated checking decisions as a \emph{weight maximizer}. 

A \textit{score-based matching mechanism} is a feasible mechanism that chooses (a randomization over) weight maximizers at almost every $r \in V$, for some $s\in\calS$. 
%Within this class of mechanisms, both the score profile and the lottery over weight maximizers are the principal's choice variable. 
Our first main result shows that we can restrict attention to this class of mechanisms; it also provides a constructive path towards the optimal score profile and thus the optimal mechanism. 
Let $D(s)=\E[\Phi(v;s)]$ denote the expected maximum weight given $s\in\mathcal{S}$.

\begin{theorem}[Optimality of score-based matching]
\label{thm:dual}
A BIC mechanism is optimal if and only if it is a score-based matching mechanism and each agent's interim unchecked quality is constant almost surely, i.e., there exists $b=(b_1,\dots,b_n)$ such that 
\begin{equation}
    \label{eq:cic}
     B_i(r_i)=b_i
 \qquad\text{for all }i\text{ and almost  all }r_i\in V_i.
\end{equation}
Every optimal BIC mechanism chooses (a randomization over) weight maximizers for $s \in \calS$ at almost every $r\in V$
if and only if $s$ solves 
\[
\min_{s\in\calS}\ D(s).
\]
The optimal welfare $W^*$ equals $\min_{s\in\calS}D(s)$, which is attainable by nondecreasing scores with $\underline v_i\le s_i(v_i)\le\bar v_i$ for every agent $i$ and value $v_i$.
\end{theorem}

Theorem \ref{thm:dual} reduces the search for optimal allocation and checking rules to the choice of agent-specific score functions. In the single-object environment of \cite{BDL2014}, an optimal score function for each agent $i$ is $s_i(v_i) = \max\{s_i^*,v_i-c_i\}$, where the critical score $s_i^*$ is implicitly pinned down by the mean-preserving constraint (\ref{eq:score}), i.e.,
\[
\E[\max\{s_i^*,v_i-c_i\}]=\E[v_i].
\]
Their optimal mechanism is a favored-agent mechanism: The agent $i$ with the highest $s_i^*$ is favored, with ties broken by a fixed priority order. If every rival's net report $r_j-c_j$ is at most $s_i^*$, $i$ receives the object unchecked. Otherwise, the principal checks the highest net report among all agents and gives the object to that agent if his report is verified true. With items of different qualities, reports alone no longer determine whether the recipient is checked. Item quality also affects checking: Checking agent $i$ costs $c_i$ whichever item he receives, but its gain in weight is $q_k[r_i-s_i(r_i)]-c_i$. Thus the same report may warrant checking for a high-quality item and remain unchecked for a low-quality item. This is why the mechanism evaluates each agent-item pair before choosing an assignment.

The report-independent unchecked quality in condition (\ref{eq:cic}) captures incentive compatibility. Recall that BIC requires $T_i(r_i)\ \ge\ B_i(r_i')\text{ for all } r_i,r_i'\in V_i$, which is equivalent to 
\[
b_i\equiv \inf_{r_i} T_i(r_i)\ \ge\ B_i(r_i') \text{ for all } r_i'\in V_i.
\]
Condition (\ref{eq:cic}) says that, in an optimal mechanism, this inequality holds with equality for $F_i$-almost every report $r_i'$. To see it, suppose $B_i(r_i') < b_i$ on a set of reports $r_i'$ of positive probability. Then the principal can raise some $x_{ik}^0(r_i', v_{-i})$  over a positive measure set of $v_{-i}$ while maintaining $x_{ik}$ (by reducing $x_{ik}^1$) and the constraint above. This would reduce checking cost without affecting the allocative surplus.
Therefore, an optimal BIC mechanism must satisfy condition (\ref{eq:cic}). Conversely, it is straightforward to verify that constant unchecked quality at every report
makes truthful reporting optimal: Because a detected liar loses his item, any misreport by agent $i$ yields only the expected unchecked quality $b_i$. A truthful report yields at least as much, since he also receives any item assigned with checking. 

This report-independent guarantee also explains why scores can be used to evaluate unchecked assignments. Write the principal's objective as
\[
W(x) = \E_v\Big[\sum_{i\in N} \underbrace{\sum_{k=1}^n\big(q_k \,x_{ik}^0(v)}_{\mathbb{E}_{v_{-i}}[\cdot]=B_i(v_i)}\,v_i + (q_kv_i-c_i)\, x^1_{ik}(v)\big)\Big].
\]
Scores can place more weight on some reports and less on others while preserving the mean. Since unchecked quality is independent of the report, i.e., $B_i(v_i) \equiv b_i$ for almost every $v_i$, this reweighting leaves its expected welfare contribution unchanged: $b_i\E[v_i]=b_i\E[s_i(v_i)]$. Checked assignments continue to enter the matching objective through net surplus $q_k v_i - c_i$.

\subsection{Allocation distortions and lotteries}\label{sec:distortions}

In this subsection, we use an example to illustrate three features of optimal mechanisms. First, they may sacrifice allocative surplus of low-quality items to save checking costs, thereby creating allocative distortion. Second, they may nontrivially randomize both allocation and checking decisions. Third, conditional on receiving an item of a given quality, an agent's probability of being checked need not increase with his reported value. These features contrast sharply with the single-object optimal mechanisms in \cite{BDL2014}.

\begin{example}[Distortion and randomization at optimum]\label{ex:three-values}
Consider three agents whose values are i.i.d.~and uniformly distributed on $\{2,3,4\}$. The common checking cost is $c=1/4$, and the item qualities are $(q_1,q_2,q_3) = (1,1/3,0)$. Call the three values \textit{low}, \textit{middle}, and \textit{high}, and the two positive-quality items \textit{premium} and \textit{basic}. The following symmetric mechanism is optimal:
\begin{enumerate}[label=\textup{(\roman*)}]
\item \label{item:allocation1} Assign the premium item to an agent with the highest report, breaking ties uniformly.
\item \label{item:allocation2} If the remaining two reports coincide, assign the basic item by breaking the tie uniformly. If the remaining two reports are $4$ and $2$ or $4$ and $3$, assign  the basic item to the high reporter. If the remaining reports are $3$ and $2$, assign the basic item to the low reporter with probability $1/6$ and to the middle reporter with probability $5/6$.
\item \label{item:checking} Check any middle-value premium recipient with probability one and any high-value premium recipient with probability $35/38$. Check nobody else.
\end{enumerate}
Under this mechanism, each agent receives interim unchecked quality $B_i(r_i) = 23/162$ at every report. The mechanism attains welfare
\[
W^*=\frac{955}{216}.
\]
\end{example}

Since the unchecked quality is report-independent, this mechanism satisfies \eqref{eq:BIC}. To see why it is optimal, consider the common scores
\[
s(2)=s(3)=\frac{21}{8},\qquad s(4)=\frac{15}{4},
\]
which satisfy the mean-preserving constraint, i.e., $\E[s(v_i)]=3=\E[v_i]$. 
Recall that the weight of assigning item $k$ to agent $i$ who reports $r_i$ is defined as
$
w_{ik}(r_i;s)=\max\{q_ks(r_i),\ q_kr_i-c_i\}.
$
The resulting weights are listed below.
\begin{center}
\renewcommand{\arraystretch}{1.08}
\begin{tabular}{ccccc}
\toprule
$r_i$ & $w_{i1}(r_i)$ & $w_{i2}(r_i)$ & $w_{i3}(r_i)$ & $w_{i1}(r_i)-w_{i2}(r_i)$ \\
& (premium) & (basic) & (zero quality)  & \\
\midrule
$2$ & $21/8$ & $7/8$ & $0$ &  $7/4$ \\
$3$ & $11/4$ & $7/8$ & $0$ &  $15/8$ \\
$4$ & $15/4$ & $5/4$ & $0$ &  $5/2$ \\
\bottomrule
\end{tabular}
\end{center}

The table shows that both $w_{i1}(r_i)$ and $w_{i1}(r_i)-w_{i2}(r_i)$ strictly increase with $r_i$. This supports efficient allocation of the premium item. To see why, suppose instead that an assignment $\mu$ gives the premium item to agent $i$ even though agent $j$ reports $r_j>r_i$. If $q_{\mu(j)}=0$, swapping their items raises total weight by $w_{j1}(r_j)-w_{i1}(r_i) = w_{i1}(r_j)-w_{i1}(r_i)>0$, where the equality follows from symmetry among agents. If $q_{\mu(j)}=1/3$, the gain is
\[
\bigl[w_{j1}(r_j)-w_{j2}(r_j)\bigr]
-\bigl[w_{i1}(r_i)-w_{i2}(r_i)\bigr]>0.
\]
Hence every weight maximizer gives the premium item to a highest reporter. Once the premium item is assigned, the basic item must go to a remaining agent with the highest $w_{i2}(r_i)$: report $4$ is strictly preferred to $2$ or $3$, which are tied. 
Thus the allocation rules in \ref{item:allocation1}-\ref{item:allocation2}, including the prescribed tie-breaking lotteries, maximize total weight.
%This justifies both the allocation rules and the tie-breaking lotteries in \ref{item:allocation1}-\ref{item:allocation2}.

For checking, we compare the two effective values defining $w_{ik}(r_i;s)$. For premium, allocation without checking is strictly better at report $2$, checking is strictly better at report $3$, and the two are tied at report $4$ because $q_1s(4)=q_1\cdot4-c=15/4$. For basic and zero quality, allocation without checking is strictly better at every report. Thus the checking rule in \ref{item:checking}, including its randomized checking of high-report premium recipients, is consistent with weight maximization. 
These properties establish optimality of the displayed mechanism by Theorem~\ref{thm:dual}. The omitted details are provided in Appendix~\ref{app:three-values}.

The example illustrates three implications for allocation and checking:
\begin{enumerate}[leftmargin=0.9\parindent]
\item \textbf{Allocative distortion.} Efficient assignment yields surplus $14/3$ but requires expected checking costs of at least $7/27$, so its welfare is at most $14/3-7/27<W^*=955/216$. Some distortion is therefore necessary. A comparison with \citet{BDL2014} illustrates two types of distortion. The first gives priority to a favored agent: when competing claims are sufficiently low, the favored agent receives the object without a check even if another agent reports a higher net value (e.g., $i$ is favored and $v_i-c_i<v_j-c_j<s_i^*$). The second, illustrated by our symmetric mechanism, relaxes priority for higher reports at a particular quality tier. The premium item always goes to a highest report. For the basic item, however, reports $2$ and $3$ have the same assignment weight. At $r=(2,3,4)$, the agent reporting $4$ thus receives the premium item, while the agent reporting $2$ receives the basic item with probability $1/6$ ahead of the agent reporting $3$. %Giving a low-value agent this chance reduces his gain from reporting $3$ while preserving efficient assignment of the premium item.

\item \textbf{Lottery.} At the profile $(2,3,4)$, the basic item is randomized between two agents with different values. This differs from ordinary tie-breaking (which could be arbitrary): The specific lottery here serves to keep the unchecked quality $B_i(r_i)$ constant across reports. This distinctive form of randomization is another substantial departure from \cite{BDL2014} and \cite{ChuaHuLiu2023}. While both allocation and checking can be deterministic in those settings, allocation lotteries are necessary for optimality in Example \ref{ex:three-values}; see Proposition \ref{prop:distortion} below.

\item \textbf{Non-monotone checking probability.} Conditional on receiving the premium item, a middle value is always checked, while a high value is checked with probability $35/38$. Thus a higher report can lead to a lower checking probability even when the assigned quality is held fixed. Non-monotone checking probability is a third departure from \cite{BDL2014}. In their optimal favored-agent mechanism, a higher report must lead to a weakly higher checking probability conditional on receiving the object. 
In Example~\ref{ex:three-values}, some agent's checking probability must be non-monotone in this sense in every optimal mechanism; see Proposition~\ref{prop:distortion} below.
\end{enumerate}

%The first allocative distortion is similar to the one in \cite{BDL2014} and \cite{ChuaHuLiu2023}: The optimal mechanism sacrifices some allocative surplus to save checking cost; a favored agent can receive the good even when a higher-value agent receives nothing (e.g, $i$ is favored and $v_i-c_i<v_j-c_j<s_i^*$). In contrast, the second allocative distortion concerns only the basic item and is specific to the heterogeneous-item setting. %\footnote{Note that the mechanism is symmetric, so the distortion here does not arise from a favored-agent as in \citet{BDL2014}.} 

We show that the distortion in the allocation of the basic item, the use of allocation lotteries, and non-monotone checking are \textit{necessary} for optimality.

\begin{proposition}
    \label{prop:distortion}
    In Example \ref{ex:three-values}, every optimal mechanism transfers an ex ante expected quality of $1/54$ from middle to low values relative to efficient assignment. Moreover, every optimal mechanism randomizes over assignments at some value profile, where at least one such lottery must randomize the allocation of the basic item between a low and a middle value.
    Finally, in every optimal mechanism, some agent is checked with strictly lower probability, conditional on receiving the premium item, when he reports the high value than when he reports the middle value.
\end{proposition}

Here, a lottery is necessary even when asymmetric treatment and arbitrary randomized checking are allowed. We have seen before that the tie in assignment weights makes a lottery possible. What makes it necessary is that incentives pin down the expected quality assigned to low reports at a level that no deterministic assignment rule can deliver.
Non-monotone checking is necessary for a similar reason: incentives pin down the expected probability of checking high reports at $35/54$, below the probability $38/54$ that the premium item goes to a high report, while a middle report is checked whenever it receives the premium item.

\subsection{Bayesian and ex post incentives}\label{sec:expost}

In their single-object environment, \citet[Theorem~1 and Remark~1]{BDL2014} show that an optimal BIC mechanism can be chosen to be ex post incentive compatible. A general welfare equivalence in their setting is established in \cite{ErlansonKleiner2019}.\footnote{This equivalence allows the principal to optimize over the smaller class of ex post incentive compatible mechanisms. Similar equivalence results exist in standard one-dimensional mechanism design %setting with single-crossing and 
with quasi-linear utilities \citep{MookherjeeReichelstein1992,ManelliVincent2010,Gershkov2013}.}
%Heterogeneous item qualities can break this welfare equivalence: in Example~\ref{ex:three-values}, requiring ex post truthfulness strictly reduces optimal welfare. 
We show that this welfare equivalence holds with two distinct qualities and can fail with three.

More precisely, Bayesian incentives compare truthful reporting with a deviation after averaging over opponents' values. Under \emph{ex post incentive compatibility}, truthful reporting must remain optimal for every realization of opponents' values when those opponents report truthfully. For $r_i\in V_i$ and $v_{-i}\in V_{-i}$, define
\[
T_i(r_i\mid v_{-i})=\sum_kq_kx_{ik}(r_i,v_{-i}),\qquad
B_i(r_i\mid v_{-i})=\sum_kq_kx^0_{ik}(r_i,v_{-i}).
\]
A mechanism is ex post incentive compatible (EPIC) if
\begin{equation}\label{eq:EPIC}
T_i(r_i\mid v_{-i})\ge B_i(r_i'\mid v_{-i})
\qquad\text{for all }i,\ r_i,r_i'\in V_i,\ v_{-i}\in V_{-i}.\tag{EPIC}
\end{equation}
%These conditional qualities average over the mechanism's allocation and checking lotteries. Ex post incentive compatibility therefore fixes opponents' values while evaluating expected utility over the mechanism's randomization. 
Let $W_{\mathrm{EP}}^*$ be optimal welfare subject to \eqref{eq:EPIC}. Every EPIC mechanism is BIC, so $W^*\ge W_{\mathrm{EP}}^*$.

Consider a low-value agent in Example~\ref{ex:three-values} whose two opponents both have high values. Truthful reporting gives him zero quality. Reporting high instead puts him in a tie with both opponents, so he receives the unchecked basic item with probability $1/3$. Since that item has quality $1/3$, this event alone contributes $1/9$ to his expected assigned quality. The deviation is therefore profitable against opponents' ex post high values, 
even though truthful reporting is Bayesian optimal after averaging over opponents' values. Therefore, the displayed mechanism in Example \ref{ex:three-values} is BIC but not EPIC. The following proposition establishes the stronger conclusion that no EPIC mechanism can attain the Bayesian optimum.

\begin{proposition}[The welfare cost of ex post incentives]\label{thm:expost-gap}
In Example~\ref{ex:three-values},
\begin{equation}\label{eq:expost-gap}
W_{\mathrm{EP}}^*=\frac{119}{27},
\qquad W^*-W_{\mathrm{EP}}^*=\frac1{72}>0.
\end{equation}
\end{proposition}

An optimal EPIC mechanism still assigns the premium item efficiently, but gives the basic item to a lower report more often and reduces checks accordingly. 
%to the opponents' reports. 
Relative to this mechanism, the optimal BIC mechanism gains $5/162$ in expected allocation surplus and conducts $11/162$ additional checks. At cost $1/4$ per check, the allocation gain exceeds the added checking cost by $1/72$. The welfare advantage of BIC thus comes from a better allocation that more than compensates for the additional checks. Appendix~\ref{app:expost} gives the full EPIC mechanism and proves its optimality. % while allowing arbitrary assignment lotteries and asymmetric treatment.

\paragraph{Two distinct quality tiers.}\label{sec:positive}
Proposition~\ref{thm:expost-gap} uses three distinct qualities: premium, basic, and exclusion. With only two distinct quality tiers, an optimal Bayesian mechanism can again be chosen to satisfy ex post incentive compatibility. Suppose there are $k_H$ premium items of quality $q_H$ and $n-k_H$ basic items of quality $q_L$, where $1\le k_H<n$ and $0\le q_L<q_H$. Values are independent, and both their distributions and checking costs may differ across agents. When $q_L=0$, lower-tier assignments represent exclusion: $k_H=1$ recovers the single-object environment of \citet{BDL2014}, while $k_H>1$ gives the homogeneous multi-unit environment studied by \citet{ChuaHuLiu2023}. Allowing $q_L>0$ extends these settings to a positive basic desirability for every agent. We prove BIC-EPIC equivalence under two tiers in Appendix~\ref{app:positive}.

%With three qualities, a strict welfare gap can arise even when every Bayesian optimum assigns efficiently. To see this, consider the $p=1/4$ example in Figure~\ref{fig:quality} at $q_L=1/2$. The optimal scores in Theorem~\ref{thm:binary} strictly favor efficient assignment and leave every basic recipient unchecked. At the all-high profile, some agent therefore has a positive chance of receiving the basic item unchecked. If that agent's value were low, reporting truthfully against the same two high reports would give him the zero-quality item, whereas reporting high would give him a positive expected quality. Thus no Bayesian optimum is ex post incentive compatible. The welfare gap can arise even without a lottery between distinct reports.

\section{Binary values and comparative statics}\label{sec:binary-analysis}

With i.i.d.~binary values and common checking costs, Theorem~\ref{thm:dual} yields an explicit optimal mechanism for every quality vector. We apply this solution to study how the expected number of checks under the optimal mechanism change with the quality vector and the value distribution.
%premium benefits, basic benefits, and exclusion, then study changes in basic quality, coverage, and the value distribution.

\subsection{Optimal mechanism with binary values}\label{sec:binary}

Suppose agents' values are i.i.d.~on $\{v_L,v_H\}$, where $0<v_L<v_H$ and the high value $v_H$ occurs with probability $p\in(0,1)$. They have common checking cost $c>0$. The item qualities remain arbitrary, ranked as $q_1\ge \cdots \ge q_n \ge 0$. 
In this environment, we apply Theorem~\ref{thm:dual} to construct an optimal \textit{quality-cutoff} mechanism. We first present its algorithmic construction and then explain its optimality using the score characterization.
%in Theorem \ref{thm:dual}.
%determines its cutoffs.

The algorithm uses two benchmark assignment rules. 
Under \emph{efficient assignment}, high-report agents receive the highest-quality items and low-report agents receive the remaining items, with uniform tie-breaking within each report group. \emph{Uniform assignment} ignores reports and assigns items uniformly at random. 
Under uniform assignment without checking, every report yields the same interim quality, so BIC holds automatically. Now consider the checking needed to sustain efficient assignment. Let $R:=\mathbb{E}_v\left[\sum_i\bigl(T_i(v_i)-B_i(v_i)\bigr)\right]$ denote the expected total checked quality in a mechanism that (i) assigns items efficiently at every report profile, (ii) leaves low reports unchecked, and (iii) subject to (i), (ii), and BIC, minimizes the expected cost of checking high reports. Appendix~\ref{app:binary} gives $R$ in terms of the primitives.
Each check costs $c$ and contributes the quality of the assigned item toward $R$. Thus the least-cost way to reach $R$ is to check high-report recipients in descending order of item quality.

More formally, let $M$ denote the number of high reports. Under truthful reporting, $M$ follows the binomial distribution $\mathrm{Bin}(n,p)$. 
Under efficient assignment, item $k$ goes to a high-report agent exactly when $M\ge k$. Thus, committing to check high-report recipients of item $k$ contributes $q_k\PP(M\ge k)$ to $R$. If all items have the same quality, then $R=0$ and any assignment without checks is optimal. For $R>0$, let $\hat{k}$ be the first rank satisfying
\[
\sum_{j=1}^{\hat{k}-1}q_j\PP(M\ge j)<R
\le\sum_{j=1}^{\hat{k}}q_j\PP(M\ge j).
\]
Let $\bar v :=(1-p)v_L+pv_H$ denote the population mean and let $\tau:=v_H-\bar v$ 
%=(1-p)(v_H-v_L)$
be the high value's premium. For $R>0$, the quality-cutoff mechanism takes one of three forms below, depending on how $c$ compares with $q_{\hat{k}}\tau$ and $q_1\tau$.
%The quality-cutoff algorithm fixes all cutoffs and lottery probabilities from the primitives before reports arrive. Never check low reports, and use uniform tie-breaking whenever reports determine priority.  For $R>0$, use the applicable case below:
\begin{enumerate}[label=\textup{(\arabic*)}]
\item \textit{Efficient assignment.} If $c<q_1\tau$ and $c\le q_{\hat{k}}\tau$, assign items efficiently. 
%Consider an agent who reports high and is assigned item $k$, where $k$ is the item's rank in the quality ordering $q_1\ge\cdots\ge q_n$. 
%If the recipient of item $k$ reports high, check him with probability one if $k<\hat{k}$, zero if $k>\hat{k}$, and $\alpha$ if $k=\hat{k}$, where
Check high-report recipient of item $k$ with probability one if $k<\hat{k}$, zero if $k>\hat{k}$, and, if $k=\hat{k}$, probability
\[
\alpha :=
\frac{R-\sum_{j=1}^{\hat{k}-1}q_j\PP(M\ge j)}
{q_{\hat{k}}\PP(M\ge\hat{k})}
\in(0,1].
\]
Leave low reports unchecked. This makes expected total checked quality equal to $R$.
\item \textit{Hybrid assignment with residual lottery.} If $q_{\hat{k}}\tau<c<q_1\tau$, define the cutoff rank
\[
\hat{k}'=\#\{k:q_k\tau>c\},
\]
where $1\le\hat{k}'<\hat{k}$. Give the best $\min\{M,\hat{k}'\}$ items to high reports, breaking ties uniformly, and check their recipients with probability one. 
%1,\ldots,\hat{k}'$, highest quality first, to high reporters until either these items or high reporters run out. Check these recipients with probability one and 
Check nobody else.

For the remaining agents and items, use a single lottery to choose between efficient and uniform assignment for the entire residual pool. Appendix~\ref{app:binary} gives the single probability of uniform assignment used at every report profile, which is chosen to ensure $B(v_H) = B(v_L)$.\footnote{Index $i$ is dropped because the displayed mechanism is symmetric across agents.} If only low reports remain, the two rules coincide.
\item \textit{Uniform assignment.} If $c\ge q_1\tau$, assign uniformly without checks.
\end{enumerate}

\begin{theorem}[Binary values]\label{thm:binary}
For i.i.d.~binary values and a common checking cost $c>0$, the quality-cutoff algorithm defines an optimal BIC mechanism for every quality vector.
\end{theorem}

The proof applies Theorem~\ref{thm:dual} using the common mean-preserving scores
\[
s(v_L)=v_L+\frac{p}{1-p}z,\qquad s(v_H)=v_H-z,
%\qquad 0\le z\le\tau.
\]
where $z = c/q_{\hat{k}}$ in case (1) and $z = \tau$ in cases (2) and (3).
%These scores leave low reports unchecked. For a high report assigned item $k$, checking gives a higher assignment weight exactly when $q_kz>c$. When $R>0$, take $z=c/q_{\hat{k}}$ in the efficient-assignment case and $z=\tau$ in the other two cases. The prescribed assignments maximize the resulting weights, while the checking probabilities and residual lottery equalize interim unchecked quality across reports. Theorem~\ref{thm:dual} then establishes optimality. Appendix~\ref{app:binary} verifies each case and gives the residual mixing probability.
Recall that assigning item $k$ to an agent who reports $r$ has effective value $q_k s(r)$ without checking and $q_k r-c$ with checking. Since $s(v_L)\ge v_L$, we have $q_ks(v_L) > q_kv_L - c$, so a low report is never checked in any weight maximizer. For a high report, checking occurs whenever $q_ks(v_H) < q_kv_H - c$, which is equivalent to $q_k z>c$, and the two terms tie when $q_k z=c$.

In case~(1), the choice $z=c/q_{\hat{k}}$ gives $q_{\hat{k}}z=c$. Thus checking is preferred above the cutoff quality, leaving the recipient unchecked is preferred below it, and either decision maximizes weight at the cutoff quality. The mechanism can therefore randomize checking at rank $\hat{k}$ to reach $R$ exactly. To see why efficient assignment maximizes total weight, note that $c\le q_{\hat{k}}\tau$ implies $z\le\tau$ and hence $s(v_H)-s(v_L)=(\tau-z)/(1-p)\ge 0$. 
Since $w_{ik}(v_L)=q_k s(v_L)$, the weight advantage of assigning item $k$ to a high report is
\[
w_{ik}(v_H)-w_{ik}(v_L)=q_k\bigl[s(v_H)-s(v_L)\bigr]+\max\{0,q_kz-c\}.
\]
Both terms are nondecreasing in $q_k$. Thus, whenever a low report receives a better item than a high report, swapping their items weakly increases total weight. Efficient assignment therefore maximizes total weight.

In case~(2), setting $z=\tau=v_H-\bar v$ gives $s(v_H)=\bar v$. Since the scores preserve the mean, $s(v_L)=\bar v$ as well. An unchecked assignment of item $k$ therefore has effective value $q_k\bar v$ at either report. Checking a high-report recipient adds $q_k\tau-c$ to weight, so the mechanism gives high reports priority for the highest-quality items with $q_k\tau>c$ and checks their recipients.

All unchecked assignments of the remaining items have the same total weight. Assigning them efficiently gives $B(v_H)>B(v_L)$ because the checks already made, up to $\hat{k}'$, fall short of $R$. Assigning them uniformly gives $B(v_H)\le B(v_L)$: For fixed opponents' reports, a low report always enters the residual pool, while a high report may receive a checked item. 
Whenever both reports can enter the pool, they face the same remaining items. 
Mixing the two assignment rules can therefore ensure $B(v_H) = B(v_L)$ and thus BIC.

In case~(3), the same constant scores apply. Since $c\ge q_1\tau$, no item offers a positive gain from checking. Uniform assignment without checks then maximizes total weight and gives each agent the same interim unchecked quality at both reports.

%To interpret the cutoff, consider how incentive compatibility determines the checking requirement $R$. Write $T(r)$ for interim quality under efficient assignment. With low reports unchecked, equal unchecked guarantees require $B(v_H)=B(v_L)=T(v_L)$. Each high report must therefore receive expected checked quality $T(v_H)-T(v_L)$, giving the total requirement $np[T(v_H)-T(v_L)]=R$. Under efficient assignment, item $k$ goes to a high-value agent exactly when $M\ge k$, so checking its high-report recipient supplies $q_k\PP(M\ge k)$ units of expected checked quality. All checks cost the same, so checking higher-quality assignments first meets $R$ at least cost and gives the cutoff $\hat{k}$.

%With low reports unchecked and equal unchecked guarantees, each unit of expected checked quality supports $\tau$ units of allocative surplus above uniform assignment. Comparing $q_k\tau$ with $c$ therefore determines whether checking item $k$ is worthwhile. When the checks required for efficiency become too costly, the principal changes who receives the unchecked items. The residual lottery improves low reporters' access to those items and reduces their incentive to exaggerate.

\subsection{Premium items, basic items, and exclusion}\label{sec:two-qualities}

We now apply Theorem~\ref{thm:binary} to an environment with at most two positive quality levels, premium and basic. Suppose $k_H\ge1$ items have premium quality $q_H$, $k_L\ge0$ have basic quality $q_L$, and the remaining $n-k_H-k_L$ items have quality zero, where $k_H+k_L\le n$ and $0<q_L<q_H$. The zero-quality items represent exclusion. %At $q_L=q_H$, the two tiers merge; at $q_L=0$, basic assignments represent exclusion.

The quality-cutoff algorithm has a simple interpretation in this environment. If $c\ge q_H\tau$, even a premium item offers no positive gain from checking, so the algorithm assigns uniformly without checks. Suppose then that $c<q_H\tau$. To determine whether the algorithm assigns efficiently, we first ask whether checking high-report recipients of premium items can supply the required expected total checked quality $R$.

Under efficient assignment, $\min\{M,k_H\}$ premium items go to high reports. Write
\[
G_H=\E[\min\{M,k_H\}],\qquad S=R-q_HG_H.
\]
Committing to check every high-report premium recipient supplies $q_HG_H$ in expected checked quality. If $S\le 0$, premium checks suffice to reach $R$ (regime A). If $S>0$, efficient assignment requires an additional $S$ units of expected checked quality from basic items. The comparison of $c$ with $q_L\tau$ then determines whether the algorithm assigns efficiently (regime B) or uses the residual lottery (regime C). Table~\ref{tab:binary-regimes} summarizes these regimes and the uniform-assignment case. Assume uniform tie-breaking within each report group and let $E$ denote the expected number of agents checked or, for short, \textit{expected checks}.

%Theorem~\ref{thm:binary} gives an optimal mechanism for this environment. Its quality-cutoff algorithm takes the form summarized in Table~\ref{tab:binary-regimes}. To see how its cutoffs yield these regimes, write
%\[
%G_H=\E[\min\{M,k_H\}],\qquad S=R-q_HG_H.
%\]
%Here $G_H$ is the expected number of high-report premium recipients under efficient assignment, and $S$ is the shortfall in checked quality after checking all of them. If $c\ge q_H\tau$, uniform assignment without checks is optimal. For $c<q_H\tau$, the algorithm's cutoff determines the remaining regimes.

\textbf{Regime A.} Suppose $S\le0$.
%, premium checks suffice to meet $R$. 
When $R>0$, the cutoff $\hat{k}$ lies in the premium tier. Since $q_{\hat{k}}=q_H$ and $c<q_H \tau$, case (1) of the quality-cutoff algorithm applies and the mechanism assigns efficiently. Each premium check supplies $q_H$ units of checked quality, giving expected checks $E=R/q_H$. Since all premium items have the same quality, one can check each high-report premium recipient with the same probability $R/(q_HG_H)$. This also gives no checks when $R=0$.

\textbf{Regime B.} Suppose $S>0$ and $c\le q_L\tau$. Premium checks alone fall short of $R$, while checking all high-report recipients of positive-quality items supplies at least $R$. The cutoff therefore lies in the basic tier. Since $q_{\hat{k}}=q_L$ and $c\le q_L\tau$, case~(1) still applies. 
The mechanism assigns efficiently, checks every high-report premium recipient, and obtains the remaining checked quality $S$ from basic checks. 
Each basic check contributes $q_L$, giving $E=G_H+S/q_L$. Write $G_L=\E[\min\{(M-k_H)^+,k_L\}]$ for the expected number of high-report basic recipients under efficient assignment. Checking each of them with probability $S/(q_LG_L)$ meets the shortfall; this probability is at most one again because $q_HG_H+q_LG_L \ge R$.
%Uniform tie-breaking within each report group ensures that supplying $R$ in this way gives each agent $B(v_H)=B(v_L)$.%Under uniform tie-breaking, these common probabilities within each tier preserve the algorithm's expected checked quality for each report and hence its unchecked guarantees.

\textbf{Regime C.} Suppose $S>0$ and $q_L\tau<c<q_H\tau$. Only premium items satisfy $q_k\tau>c$, so case (2) of the algorithm applies with $\hat{k}'=k_H$. 
The mechanism assigns $\min\{M,k_H\}$ premium items to high reports and checks their recipients. It assigns all remaining items by the residual lottery without further checks. Hence $E=G_H$.

%For each unit of checked quality forgone, replacing basic checks with the residual lottery saves $c/q_L$ in checking costs and sacrifices $\tau$ in allocative surplus. At $c=q_L\tau$, the two choices tie and the algorithm selects B.

\begin{table}[h!]
\centering\small
\begin{tabular}{@{}>{\raggedright\arraybackslash}p{.08\textwidth}>{\raggedright\arraybackslash}p{.23\textwidth}>{\raggedright\arraybackslash}p{.43\textwidth}>{\raggedright\arraybackslash}p{.17\textwidth}@{}}
\toprule
Regime & Condition & Applicable case & Expected checks\\
\midrule
A & $S\le0$; $c<q_H\tau$ & (1) Efficient assignment with $q_{\hat{k}} = q_H$ &   $R/q_H$\\
B & $S>0$; $c\le q_L\tau$ & (1) Efficient assignment with $q_{\hat{k}} = q_L$ &   $G_H+S/q_L$\\
C & $S>0$; $q_L\tau<c<q_H\tau$ & (2) Hybrid assignment with residual lottery &   $G_H$\\
Uniform & $c\ge q_H\tau$ & (3) Uniform assignment    &   $0$\\
\bottomrule
\end{tabular}
\caption{An optimal mechanism with premium items, basic items, and exclusion when $R>0$.}
\label{tab:binary-regimes}
\end{table}

We next study how basic provision and agents' values affect expected checks and optimal welfare. We focus on basic provision for the following reason: Under efficient assignment, a high report has priority for premium items, so improving premium quality weakly widens the interim quality gap $T(v_H)-T(v_L)$. Improving basic quality can, however, move the gap in either direction. 
%Holding premium provision fixed, we vary first the quality of basic items and then their number.
%Finally, we vary the value distribution to distinguish increases in the value of provision from increases in the gain from selecting high-value agents. 
%Table~\ref{tab:binary-regimes} shows how the mechanism changes with either tier's quality or number of items. We focus on basic provision because its incentive role depends on whom it reaches. We consider two policy choices: improving basic quality with coverage fixed, and expanding coverage at the existing basic quality. The first changes the benefit per recipient; the second changes how many agents are served. Together, these comparisons show when basic provision strengthens or weakens incentives to exaggerate. We then vary the value distribution to distinguish increases in the value of provision from increases in the gain from selecting high-value agents.
%We measure checking by \emph{expected checks}, the expected number of agents checked. 
Throughout the comparative statics, we use the mechanisms in Table~\ref{tab:binary-regimes} with the implementations detailed above, including the choices at cost ties. % specified in the table. 
Away from cost ties, every optimum has the same expected checks; Appendix~\ref{app:two-tier-table} proves this claim.

\subsubsection{Basic quality}

We first vary basic quality $q_L$ in $(0,q_H)$ while fixing the tier sizes $k_H\ge1$ and $1\le k_L\le n-k_H$. All other primitives are also fixed.
%the population, binary value distribution, checking cost, and premium quality.
%Assume $c<q_H\tau$ as before to exclude the no-check case.
%; otherwise, the selected mechanism uses no checks at any basic quality. 
The effect of improving $q_L$ on expected checks $E$ depends on which value benefits from better basic items. 

Under uniform assignment, each basic item goes to a high-value agent with probability $p$.
Under efficient assignment, a basic item at rank $j$ goes to a high-value agent with probability $\PP(M\ge j)$; thus, on average, a basic item goes to a high-value agent with probability
\[
\pi_L:=\frac{1}{k_L}\sum_{j=k_H+1}^{k_H+k_L}\PP(M\ge j).
\]
%Uniform assignment gives high-value agents their population share $p$. 
%Comparing $\pi_L$ with $p$ tells us which report is more likely to receive a basic item under efficient assignment. 
If $\pi_L>p$, 
high-value agents receive more than their population share of basic items under efficient assignment, so 
a high report is more likely to receive a basic item than a low report. Improving basic quality therefore widens the interim quality gap $T(v_H)-T(v_L)$. If $\pi_L<p$, 
a low report is more likely to receive a basic item, so 
improving basic quality narrows the gap under efficient assignment. The following implications for expected checks hold even when the optimal mechanism uses a residual lottery.
%If $\pi_L=p$, the gap is unchanged.
%We call the basic tier a \emph{prize} when $\pi_L>p$ and a \emph{safety net} when $\pi_L<p$. These terms refer to the efficient-assignment benchmark, even when the optimal mechanism uses a lottery.

\begin{proposition}[Varying basic quality]\label{prop:scarcity}
As $q_L$ varies in $(0,q_H)$, expected checks $E$ are nonincreasing if $\pi_L\le p$ and nondecreasing if $\pi_L\ge p$. In both cases, optimal welfare strictly increases in $q_L$.
%If $\pi_L=p$, expected checks are constant in $q_L$.
\end{proposition}

%Improving a safety net narrows the gap between high and low reports' expected assigned quality under efficient assignment, while improving a prize widens it. Appendix~\ref{app:scarcity} proves that the resulting comparison of checks holds across regimes.

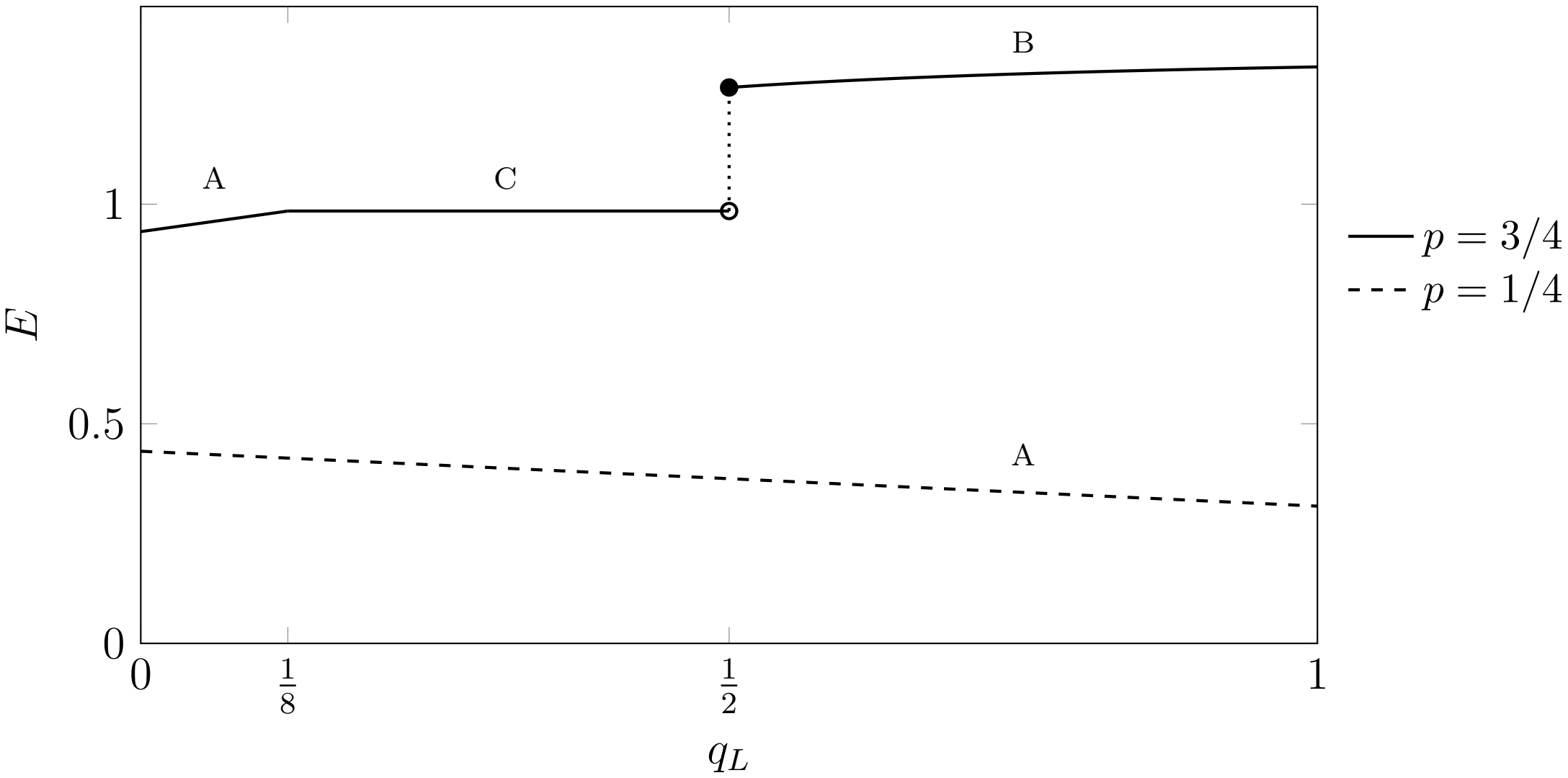
\begin{figure}[h!]
\centering
\begin{tikzpicture}
\begin{axis}[
  width=0.75\textwidth, height=0.45\textwidth,
  xmin=0, xmax=1, ymin=0, ymax=1.45,
  xlabel={$q_L$},
  ylabel={$E$},
  xtick={0,0.125,0.5,1}, xticklabels={$0$,$\frac18$,$\frac12$,$1$},
  ytick={0,0.5,1,1.5},
  legend style={draw=none, fill=none, font=\small, at={(1.12, 0.5)}, anchor=south},
  legend cell align=left,
  every axis plot/.append style={thick},
]
\addplot[black, domain=0:0.125, samples=2] {15/16+3*x/8};
\addlegendentry{$p=3/4$}
\addplot[black, dashed, domain=0:1, samples=2] {7/16-x/8};
\addlegendentry{$p=1/4$}
\addplot[black, domain=0.125:0.5, samples=2, forget plot] {63/64};
\addplot[black, domain=0.5:1, samples=60, forget plot] {87/64-3/(64*x)};
\addplot[black, dotted, forget plot] coordinates {(0.5,63/64) (0.5,81/64)};
\addplot[black, only marks, mark=o, mark options={fill=white}, forget plot] coordinates {(0.5,63/64)};
\addplot[black, only marks, mark=*, forget plot] coordinates {(0.5,81/64)};
\node[font=\scriptsize, anchor=south] at (axis cs:0.0625,1.0) {A};
\node[font=\scriptsize, anchor=south] at (axis cs:0.31,1.0) {C};
\node[font=\scriptsize, anchor=south] at (axis cs:0.75,1.31) {B};
\node[font=\scriptsize, anchor=south] at (axis cs:0.75,0.37) {A};
\end{axis}
\end{tikzpicture}
\caption{Expected checks as basic quality changes. %Parameters: $n=3$, qualities $(1,q_L,0)$, $v_L=1$, $v_H=2$, and $c=1/8$. Letters indicate the regimes in Table~\ref{tab:binary-regimes}. At $q_L=1/2$, regimes B and C are both optimal on the solid curve; the filled point marks the selected regime B.
}
\label{fig:quality}
\end{figure}

Figure~\ref{fig:quality} illustrates both possibilities for three agents, binary values $(v_H,v_L)=(2,1)$, qualities $q=(1,q_L,0)$, and checking cost $c=1/8$. The dashed curve uses $p=1/4$ and the solid curve $p=3/4$. Letters indicate the regimes in Table~\ref{tab:binary-regimes}. Both cases begin with regime A.

Since $n=3$, under efficient assignment, the basic item goes to a high-value agent when $M\ge2$, so $\pi_L=3p^2-2p^3$. When $p=1/4$, we have $\pi_L=5/32<1/4$, so the basic item disproportionately benefits low values. As $q_L$ rises, fewer premium checks are needed to sustain efficient assignment, and the dashed curve remains in regime A.

When $p=3/4$, 
%high-value agents more often compete for both items, giving 
we have $\pi_L=27/32>3/4$. Improving the basic item initially requires more premium checks (regime A), until all high-report premium recipients are checked at $q_L=1/8$. Checks then remain constant as the principal adjusts the residual lottery to maintain incentives (regime C). At $q_L=1/2$, where $q_L\tau=c$, the selected mechanism adds basic checks and restores efficient assignment (regime B). Checks jump at this switch and rise with further increases in $q_L$.

%In all cases, optimal welfare increases with basic quality. We show this in Appendix ~\ref{app:binary-results}.
%By \eqref{eq:general-welfare} in Appendix~\ref{app:binary-results}, an increase of $\delta>0$ in $q_L$ within $(0,q_H)$ raises welfare by at least $v_Lk_L\delta>0$.

\subsubsection{Basic coverage}\label{sec:coverage}

We next consider expanding coverage by replacing a zero-quality item with a basic item, so one more agent is served. Suppose $0<q_L<q_H$ and $k_H+k_L<n$. The new basic item has rank $k_H+k_L+1$; all other primitives are fixed.

%Hold the population, binary value distribution, checking cost $c>0$, premium inventory $1\le k_H<n$, and qualities $0<q_L<q_H$ fixed. If there are currently $k_L$ basic items, the new item has rank $k_H+k_L+1$.

Under efficient assignment, the new item goes to a high-value agent with probability $\PP(M>k_H+k_L)$. If this probability exceeds $p$, the addition widens the interim quality gap $T(v_H) - T(v_L)$ and raises the checked quality $R$ required for efficient assignment.
%between high and low reports' expected assigned quality 
If it falls below $p$, the addition narrows the gap and lowers $R$. In either case, checking all high-report premium recipients still supplies $q_HG_H$ in expected checked quality. The following proposition shows that expected checks under the optimal mechanism weakly increase in the first case and weakly decrease in the second, even when the mechanism uses a residual lottery.

\begin{proposition}[Expanding basic coverage]\label{prop:coverage}
For every $k_L\in\{0,\ldots,n-k_H-1\}$, replacing one zero-quality item by a basic item weakly increases the expected checks $E$ if $\PP(M>k_H+k_L)>p$ and weakly decreases them if $\PP(M>k_H+k_L)<p$. The optimal welfare
strictly increases in $k_L$.
%, and leaves them unchanged at equality. Thus, as coverage expands, expected checks first weakly rise and then weakly fall; the final addition weakly reduces checks.
\end{proposition}

As coverage expands, $\PP(M>k_H+k_L)$ falls. Successive additions can therefore first widen and then narrow the allocation gap, giving the possible rise and fall in checks. For the final addition, the probability is $p^n<p$, since efficient assignment gives the last item to a high value only when all agents have high values. %Appendix~\ref{app:coverage} proves the proposition.

\begin{figure}[h!]
\centering
\begin{tikzpicture}
\begin{axis}[
  width=0.7\textwidth, height=0.4\textwidth,
  xmin=-0.3, xmax=3.3, ymin=0, ymax=1.5,
  xlabel={$k_L$},
  ylabel={$E$},
  xtick={0,1,2,3},
  ytick={0,0.5,1,1.5},
  every axis plot/.append style={thick},
]
\addplot[black, mark=*] coordinates {(0,0.875) (1,1.1875) (2,0.875) (3,0.4375)};
\node[font=\scriptsize, anchor=south] at (axis cs:0,0.9) {A};
\node[font=\scriptsize, anchor=south] at (axis cs:1,1.21) {B};
\node[font=\scriptsize, anchor=south] at (axis cs:2,0.9) {A};
\node[font=\scriptsize, anchor=south] at (axis cs:3,0.46) {A};
\end{axis}
\end{tikzpicture}
\caption{Expected checks as basic coverage expands.}
\label{fig:generosity}
\end{figure}
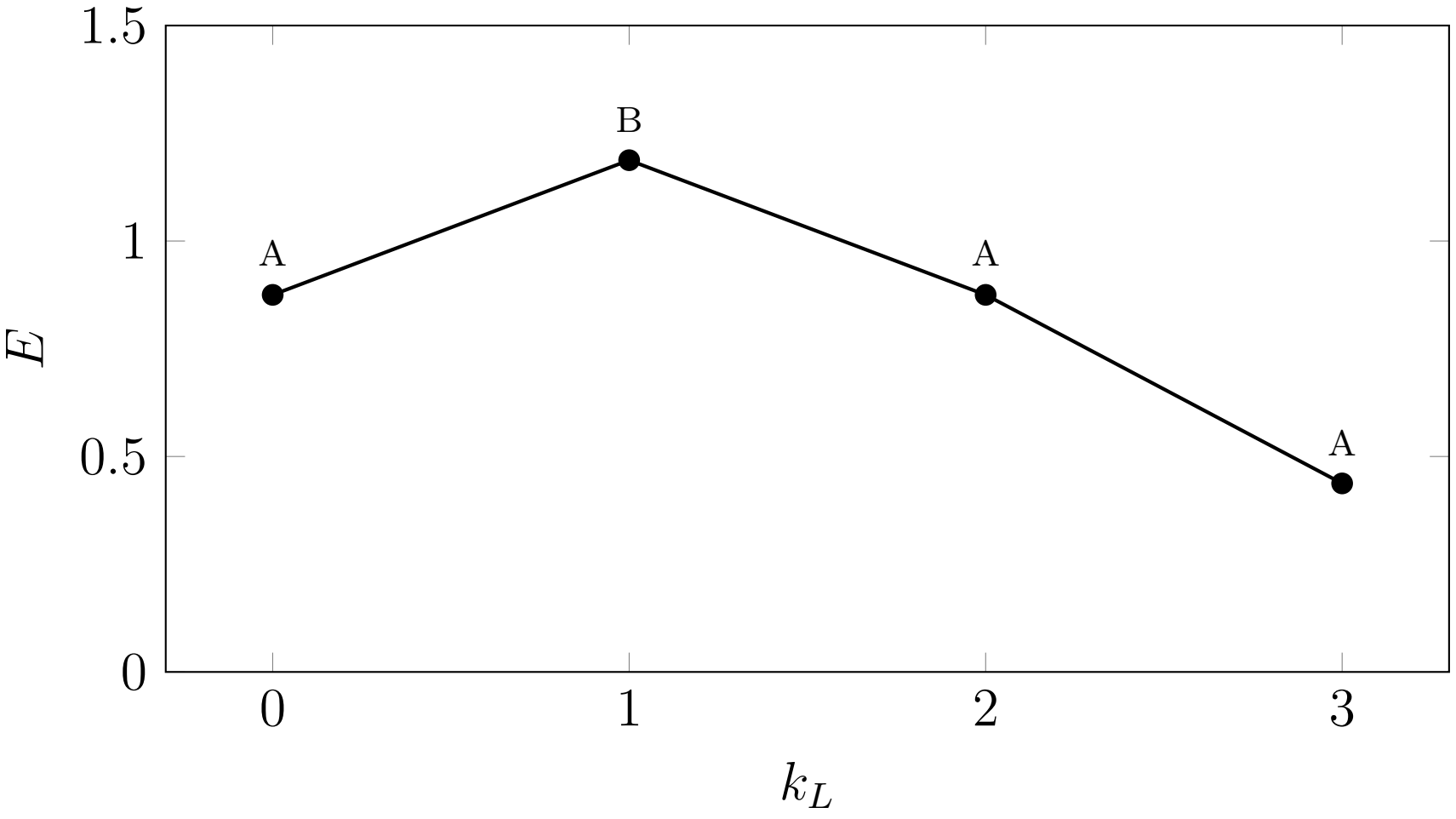

Figure~\ref{fig:generosity} illustrates this pattern with four agents, binary values $(v_H,v_L)=(2,1)$, $p=1/2$, initial qualities $q=(1,0,0,0)$, and checking cost $c=1/5$. Letters indicate the regimes in Table~\ref{tab:binary-regimes}. The basic item to be added has quality $q_L=1/2$.

%Under efficient assignment, the first added item goes to a high-value agent with probability $11/16>p$. The resulting checking requirement exceeds what premium checks can supply, so some basic recipients are checked as well (regime B). The next two probabilities, $5/16$ and $1/16$, lie below $p$. The second addition makes premium checks sufficient again (regime A), and the third reduces them further. Welfare rises at each step, as shown in the right panel.

Initially, efficient assignment requires expected checked quality $R=7/8$. Checking every high-report premium recipient would supply $15/16$, so premium checks alone suffice (regime A). Under efficient assignment, the first additional basic item goes to a high-value agent with probability $11/16>p$. This raises $R$ to $17/16$. Premium checks can still supply only $15/16$, so the mechanism checks all high-report premium recipients and obtains the remaining $2/16$ units of expected checked quality from basic checks (regime B). The second and third additions go to high-value agents with probabilities $5/16$ and $1/16$, respectively, both below $p$. The second addition brings $R$ back to $7/8$, so premium checks alone again suffice (regime A). The third lowers $R$ to $7/16$, reducing the expected number of premium checks from $7/8$ to $7/16$ since $q_H=1$.

\subsubsection{Value distribution}\label{sec:distribution}

We finally vary the value distribution while holding other primitives fixed. 
%A first-order stochastic improvement weakly raises optimal welfare, but its effect on checks depends on how the distribution changes. Raising $v_H$ increases the gain from selecting high values; raising $v_L$ reduces the welfare loss from assigning an item to a low value. Raising $p$ both makes high values more common and reduces their value premium over the population mean.
We first vary the value levels $v_L$ and $v_H$ at a fixed probability $p$, and then vary $p$ at fixed value levels. Both changes can improve the distribution in the sense of first-order stochastic dominance.

\begin{proposition}[Improving the value distribution]\label{prop:distribution}
If a binary distribution $\widetilde F$ first-order stochastically dominates $F$, then $W^*(\widetilde F)\ge W^*(F)$. 
The following comparative statics hold.
\begin{enumerate}[label=\textup{(\roman*)}]
\item Holding $p$ and the other value fixed, the expected checks $E$ are nondecreasing in $v_H$ and nonincreasing in $v_L$. Increasing both values by the same amount $a>0$ leaves the selected mechanism unchanged and raises optimal welfare by $aQ$, where $Q$ is total item quality.
\item Holding $v_L$ and $v_H$ fixed, expected checks $E$ are nondecreasing in $p$ except for at most two downward jumps. The only possible jumps in $(0,1)$ are at
\[
p_L=1-\frac{c}{q_L(v_H-v_L)},\qquad
p_H=1-\frac{c}{q_H(v_H-v_L)}.
\]
If there is a jump at $p_L$, basic checks end just above $p_L$. For $p\ge p_H$, the selected mechanism uses no checks.
\end{enumerate}
\end{proposition}

To see the intuition of part~(i), recall that efficient assignment depends only on which agents report high. 
For fixed $p$, changing the value levels leaves both the checking requirement $R$ and the checked quality available from premium checks, $q_HG_H$, unchanged. 
%The allocation and checking rules depend on the value levels only through $\tau=(1-p)(v_H-v_L)$, which scales both cost thresholds in Table~\ref{tab:binary-regimes}. Increasing the value gap therefore has the same effect on the selected mechanism as reducing checking cost. A common increase in both values leaves this gap unchanged, so the selected mechanism does not change.
The value levels enter Table~\ref{tab:binary-regimes} only through $\tau=(1-p)(v_H-v_L)$. Raising $v_H$ increases $\tau$, making it worthwhile to check high reports at a higher cost for either quality. Raising $v_L$ has the opposite effect. A common increase in both values leaves $\tau$ unchanged. %Since every item is assigned, this increases allocative surplus by $aQ$ under the same assignment and checking rules.

For part~(ii), raising $p$ has two effects. More high reports compete for the positive-quality items and low reports receive less interim quality, which weakly increases expected checks within each checking regime. At the same time, the high value's premium over the population mean, $\tau=(1-p)(v_H-v_L)$, falls. Checking therefore becomes less valuable relative to allocation by lottery. If basic checks are being used, crossing $p_L$ replaces them with a lottery; at $p_H$, uniform assignment without checks becomes optimal. These switches account for the only possible drops. %Appendix~\ref{app:distribution} proves the proposition. 

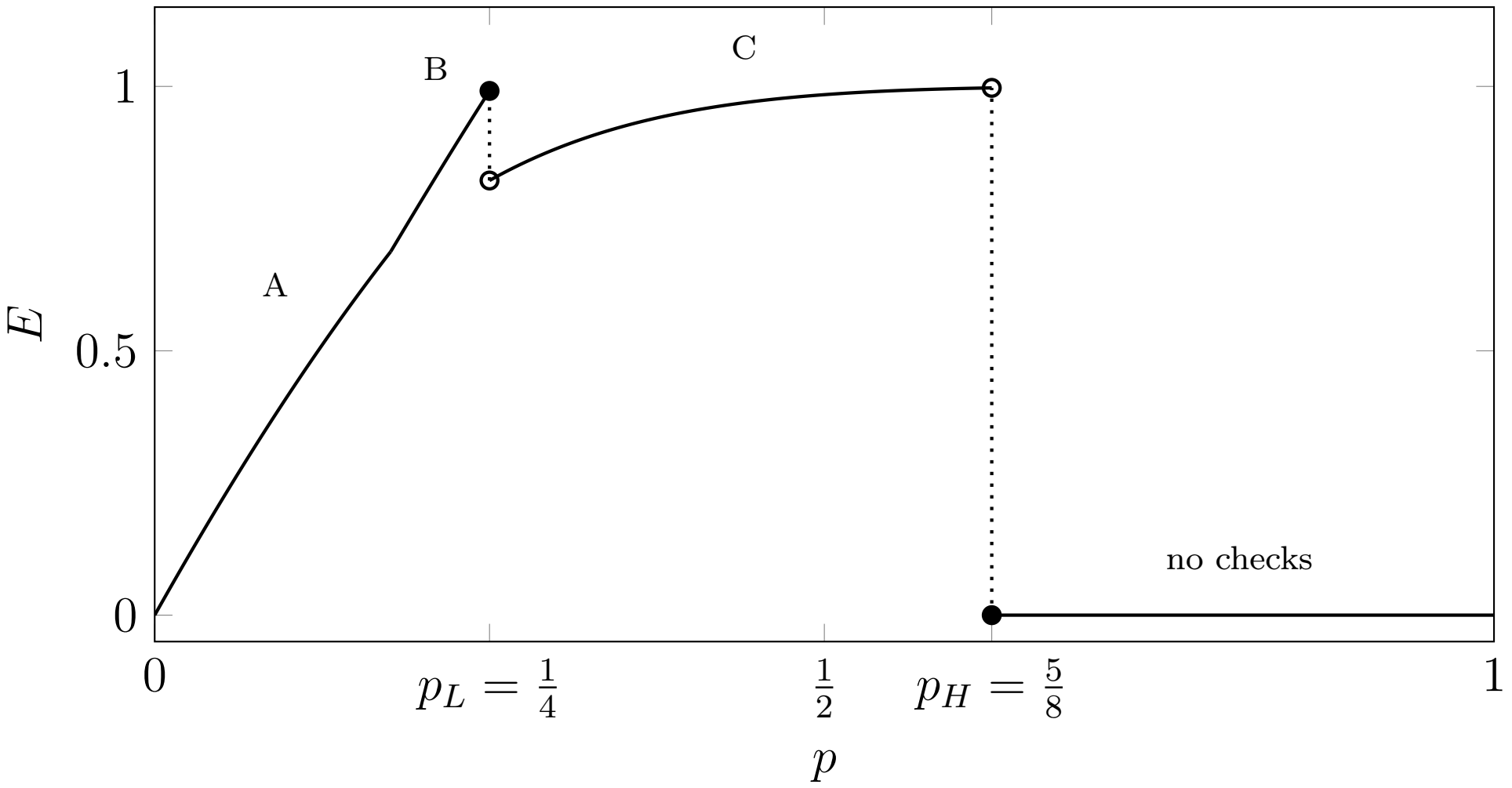
\begin{figure}[h!]
\centering
\begin{tikzpicture}
\begin{axis}[
  width=0.78\textwidth, height=0.42\textwidth,
  xmin=0, xmax=1, ymin=-0.05, ymax=1.15,
  xlabel={$p$},
  ylabel={$E$},
  xtick={0,0.25,0.5,0.625,1},
  xticklabels={$0$,$p_L=\frac14$,$\frac12$,$p_H=\frac58$,$1$},
  ytick={0,0.5,1},
  every axis plot/.append style={thick},
]
\addplot[black, domain=0:0.17620989477095764, samples=80]
  {1.5*(1-2*(1-x)^4+(1-x)^5)};
\addplot[black, domain=0.17620989477095764:0.25, samples=40]
  {3*(1-2*(1-x)^4+(1-x)^5)-(1-(1-x)^6)};
\addplot[black, domain=0.25:0.625, samples=100] {1-(1-x)^6};
\addplot[black, domain=0.625:1, samples=2] {0};
\addplot[black, dotted] coordinates {(0.25,3367/4096) (0.25,4061/4096)};
\addplot[black, dotted] coordinates {(0.625,0) (0.625,261415/262144)};
\addplot[black, only marks, mark=o, mark options={fill=white}]
  coordinates {(0.25,3367/4096) (0.625,261415/262144)};
\addplot[black, only marks, mark=*]
  coordinates {(0.25,4061/4096) (0.625,0)};
\node[font=\scriptsize, anchor=south] at (axis cs:0.09,0.57) {A};
\node[font=\scriptsize, anchor=south] at (axis cs:0.21,0.98) {B};
\node[font=\scriptsize, anchor=south] at (axis cs:0.44,1.02) {C};
\node[font=\scriptsize, anchor=south] at (axis cs:0.81,0.055) {no checks};
\end{axis}
\end{tikzpicture}

\caption{Expected checks as the probability of a high value rises. 
%Parameters: $n=6$, qualities $(1,1/2,0,0,0,0)$, $v_L=1$, $v_H=2$, and $c=3/8$. Letters indicate the regimes in Table~\ref{tab:binary-regimes}. Filled points mark the selected mechanisms at $p_L=1/4$ and $p_H=5/8$; open points mark one-sided limits.
}
\label{fig:probability}
\end{figure}

Figure~\ref{fig:probability} illustrates both drops with six agents, qualities $(1,1/2,0,0,0,0)$, values $v_L=1$ and $v_H=2$, and checking cost $c=3/8$. Appendix~\ref{app:distribution} gives the calculations. When high values are rare, premium checks alone sustain efficient assignment (regime A). As $p$ rises, some basic checks are also needed (regime B). At $p_L=1/4$, basic checks and the residual lottery give the same welfare. The selected mechanism still uses basic checks at equality; just above this threshold, it replaces them with a lottery (regime C), reducing expected checks from about $0.99$ to $0.82$.

Between $p_L$ and $p_H$, every high-report premium recipient is checked. The premium item goes to a high reporter more often as $p$ rises, so expected checks increase again. At $p_H=5/8$, even premium checks cease to be worthwhile and expected checks fall to zero. Thus checks can rise, fall, and rise again before stopping altogether. Each increase in $p$ improves the value distribution in the first-order stochastic sense, so optimal welfare does not fall despite these changes in checks.

\section{Concluding remarks}\label{sec:conclusion}

In this paper, we analyze the vertical assignment problem with costly verification, extending the single-object allocation model of \citet{BDL2014} and the homogeneous-unit model studied by %\citet{BDL2019} and 
\citet{ChuaHuLiu2023} to items of different qualities. In contrast to the previous optimal mechanisms, optimality here can require a distortion in assigning basic items, an allocation lottery between agents with different reports, and non-monotone checking probability. Moreover, imposing ex post incentive compatibility can yield strictly lower welfare than is attainable under Bayesian incentive compatibility, breaking the equivalence in \citet{BDL2014} and, more generally, in \citet{ErlansonKleiner2019}.

For i.i.d.\ binary values and a common checking cost, we give an explicit optimal mechanism for every quality vector. We apply this solution to study how the expected checks under the optimal mechanism change with the quality vector and the value distribution. With premium provision fixed, improving basic quality can raise or lower expected checks, depending on which report is more likely to receive a basic item under efficient assignment. As basic coverage expands, expected checks can first rise and then fall. 

Three questions remain open. The first is how to extend the explicit solution in Section~\ref{sec:binary-analysis} and its comparative statics to agents with different value distributions or checking costs. A more challenging extension would allow agents to rank items differently. With a private value for each item, designing assignment and checking rules becomes a multidimensional mechanism design problem. Finally, the principal may also have a say in which items are available. This raises the broader question of how to choose item qualities jointly with the assignment and checking rules.

\appendix
\numberwithin{lemma}{section}
\numberwithin{proposition}{section}
\section{Optimal mechanisms}\label{app:general-results}

This appendix proves the results in Section~\ref{sec:general}. It begins with the score characterization, then proves the claims in Example~\ref{ex:three-values} and compares Bayesian and ex post incentives, and concludes by constructing an optimal ex post mechanism for two quality tiers.

\subsection{Proof of Theorem~\ref{thm:dual}}\label{app:proofs}\label{app:mechanisms}

We prove the theorem by finding an upper bound on welfare and asking which mechanisms attain it. Step~1 justifies the mechanism representation in Section \ref{sec:mech}. Using the representation, Step~2 makes each agent's unchecked quality report-independent. Mean-preserving scores can then replace values on unchecked assignments, so the expected maximum matching weight $D(s)$ bounds welfare. On finite supports, duality gives scores for which the bound is tight (Step~3), and we can choose them to be bounded and nondecreasing (Step~4). Equality then tells us which assignments and checking decisions an optimal mechanism can use (Step~5). Step~6 extends this characterization to general bounded distributions by finite approximation.

\noindent\textit{Step 1: Mechanism representation.}

Fix an equilibrium of any mechanism with complete assignments, as in \citet[online appendix, Section~1]{BDL2014}. Let $x^0_{ik}(v)$ and $x^1_{ik}(v)$ be the probabilities that $i$ receives $k$ without and with checking at $v$. These marginals preserve truthful payoffs and weakly lower expected checking costs. In the original mechanism, an agent who imitates another type $r_i$ until his first check obtains that type's unchecked assignments and a nonnegative payoff upon detection, hence at least $v_iB_i(r_i)$. Equilibrium therefore implies \eqref{eq:BIC}. For an ex post equilibrium the same comparison at each $v_{-i}$ gives \eqref{eq:EPIC}.

Conversely, for any feasible pair, the total assignment matrix $x(r):=(x_{ik}(r))_{i,k}$ belongs to the polytope $\calP$ of doubly stochastic matrices. To obtain a measurable Birkhoff--von Neumann lottery, repeatedly choose the lexicographically first supported perfect matching and subtract its smallest entry from every edge of that matching. The amounts subtracted are the lottery probabilities. Conditional on assigning $k$ to $i$, check him with probability $x^1_{ik}/x_{ik}$, and withhold the item if he lied. The same decomposition gives, for any weights $w_{ik}$,
\begin{equation}\label{eq:vertex}
\max_{y\in\calP}\sum_{i,k}w_{ik}y_{ik}=\max_{\mu\in\calM}\sum_iw_{i\mu(i)}.
\end{equation}

\noindent\textit{Step 2: Report-independent unchecked quality and the score bound.}

A misreport pays only when it escapes checking. If its unchecked quality is below the lowest quality available from telling the truth, the principal can cancel some checks while preserving incentives. We write $T_i^x$ and $B_i^x$ for interim total and unchecked quality under $x$.

\begin{lemma}[Report-independent unchecked quality]\label{prop:constant}
For any BIC mechanism $x$, let $b_i=\inf_{r\in V_i}T_i^x(r)$. There is a mechanism $\tilde x$ with the same total assignment, weakly fewer expected checks, and $B_i^{\tilde x}(r)=b_i$ at every report. Conversely, unchecked qualities that are constant at every report imply BIC. Thus $W(\tilde x)\ge W(x)$, and every optimal mechanism has $B_i(r)=\inf_{r'\in V_i}T_i(r')$ for $F_i$-almost every $r$.
\end{lemma}

\begin{proof}
BIC gives $B_i(r)\le b_i\le T_i(r)$ at every report. Holding assignments fixed, cancel the fraction
\[
\delta_i(r)=
\begin{cases}
\dfrac{b_i-B_i(r)}{T_i(r)-B_i(r)},&T_i(r)>B_i(r),\\
0,&T_i(r)=B_i(r),
\end{cases}
\]
of checks whenever agent $i$ reports $r$. Transfer that fraction of each $x^1_{ik}(r,v_{-i})$ to $x^0_{ik}(r,v_{-i})$. Since $0\le\delta_i(r)\le1$, the total assignment remains feasible and
\[
B_i^{\tilde x}(r)=B_i(r)+\delta_i(r)(T_i(r)-B_i(r))=b_i,
\]
including when $T_i(r)=B_i(r)=b_i$. The canceled checks account for $b_i-B_i(r)$ units of quality, with at most $q_1$ per check. Thus
\[
W(\tilde x)-W(x)\ge\sum_i\frac{c_i}{q_1}\E[b_i-B_i(v_i)]\ge0.
\]
Since $c_i>0$, optimality requires $B_i=b_i$ almost surely. Conversely, constant $B_i(r)=b_i$ implies $T_i(r)\ge B_i(r)=B_i(r')$ for every $r,r'$, which is BIC; in particular, $\tilde x$ is BIC.
\end{proof}

If $B_i(r)=b_i$ for $F_i$-almost every report $r$, we call $b_i$ agent $i$'s \emph{guarantee}. After this adjustment, agent $i$'s unchecked assignments contribute $b_i\E[v_i]$ to welfare. Any score with the same mean gives the same contribution. We can therefore evaluate unchecked matches at their scores and checked matches at their net surplus, as in the definition of the matching weights.

\begin{lemma}[Score bound]\label{lem:identity}
Let $x$ be a feasible mechanism with $B_i(v_i)=b_i$ almost surely for each agent. For every $s\in\calS$,
\begin{equation}\label{eq:identity}
W(x)=\E\Big[\sum_{i,k}\big(q_ks_i(v_i)x^0_{ik}(v)+(q_kv_i-c_i)x^1_{ik}(v)\big)\Big]
\le\E\Big[\sum_{i,k}x_{ik}(v)w_{ik}(v_i;s_i)\Big]\le D(s).
\end{equation}
\end{lemma}

\begin{proof}
By independence, $\E[v_i\sum_kq_kx^0_{ik}(v)]=\E[v_iB_i(v_i)]$, and similarly with $s_i(v_i)$ in place of $v_i$. The mean condition \eqref{eq:score} gives $\E[v_iB_i(v_i)]=b_i\E[v_i]=b_i\E[s_i(v_i)]=\E[s_i(v_i)B_i(v_i)]$, proving the equality. The first inequality takes the better checking decision on each match. The second maximizes over assignments using \eqref{eq:vertex}.
\end{proof}

By Lemma~\ref{prop:constant}, $D(s)$ therefore bounds the welfare of every BIC mechanism. Writing $W^*$ for the supremum of welfare over BIC mechanisms until an optimum is shown to exist, $W^*\le\inf_{s\in\calS}D(s)$.

\bigskip

For Steps~3--5, suppose each $V_i$ is finite. 

\noindent\textit{Step 3: Duality on finite value supports.}

To find scores that make the welfare bound tight, we impose the equalities $B_i(r)=b_i$ from Step~2 directly in the principal's problem. Their multipliers will give the adjustment from each reported value to its score. Write $f_i(r)=F_i(\{r\})>0$ and $f(v)=\prod_i f_i(v_i)$. Lemma~\ref{prop:constant} gives the equivalent linear program
\begin{equation}\label{eq:LP}
\max_{x^0,x^1\ge0,\ b\in\R^n}W(x)
\quad\text{subject to}\quad
x(v)\in\calP\ \ (v\in V),\qquad B_i(r)=b_i\ \ (i\in N,\ r\in V_i).
\end{equation}
The feasible set contains a fixed assignment without checks and is compact, since all probabilities lie in $[0,1]$ and $0\le b_i\le q_1$. Hence the maximum is attained, and $W^*$ is the value of \eqref{eq:LP}.

Attach multipliers $\lambda_i(r)$ to the equalities $B_i(r)=b_i$. The Lagrangian
\[
\mathcal L(x,b;\lambda)=W(x)+\sum_{i,r}\lambda_i(r)(B_i(r)-b_i)
\]
has finite supremum over the free $b_i$ only if $\sum_r\lambda_i(r)=0$ for every $i$. Writing $s_i(r)=r+\lambda_i(r)/f_i(r)$, this restriction is exactly the mean condition \eqref{eq:score}, and each $s\in\calS$ arises in this way. At profile $v$, the coefficients on $x^0_{ik}(v)$ and $x^1_{ik}(v)$ are then $f(v)q_ks_i(v_i)$ and $f(v)(q_kv_i-c_i)$. Choosing the better checking decision and maximizing over assignments gives $f(v)\Phi(v;s)$. Summing over profiles, the dual objective is $D(s)$. Finite linear programming duality gives $W^*=\min_{s\in\calS}D(s)$ and a minimizing score profile.

\noindent\textit{Step 4: Monotone minimizing scores.}

We now select among the minimizers from Step~3. A higher report makes checking more attractive, so raising an unchecked score by a given amount adds weakly less to the maximum weight at a higher report. This lets us pool scores that are out of order while preserving optimality. The bounds depend only on the value range, so they survive the refinement in Step~6.

\begin{lemma}[Monotone, bounded scores]\label{prop:str-monotone}
On finite supports there is a nondecreasing minimizing score profile with
\[
 \underline v_i\ \le\ s_i(r)\ \le\ \bar v_i
 \qquad (r\in V_i).
\]
\end{lemma}

\begin{proof}
Among all minimizing profiles, choose one that minimizes $\sum_i\E[s_i(v_i)^2]$. Such a profile exists because the set of minimizers is closed and the second moment has compact sublevel sets on finite supports. Fix $i$ and $v_{-i}$. Let $a_k$ be the maximum total weight of agents other than $i$ when item $k$ is reserved for $i$ and they are matched to the remaining items, and put $A(z)=\max_k\{q_kz+a_k\}$. At own value $r$ and score $z$, the maximum weight is
\begin{equation}\label{eq:str-H}
g(r,z)=\max\{A(z),A(r)-c_i\}.
\end{equation}
The function $A$ is convex and nondecreasing. So is $g(r,\cdot)$, and the gain $g(r,z')-g(r,z)$ from raising a score from $z$ to $z'>z$ decreases weakly with $r$, since the checking option $A(r)-c_i$ increases.

Suppose $r<t$ have inverted scores $z=s_i(r)>s_i(t)=y$. Pool them at their average $m:=[f_i(r)z+f_i(t)y]/[f_i(r)+f_i(t)]$. The gain in weight from raising the score at $t$ is at most the loss from lowering it at $r$, after weighting by the report probabilities. Indeed,
\[
 f_i(t)[g(t,m)-g(t,y)]
 \le f_i(t)[g(r,m)-g(r,y)]
 \le f_i(r)[g(r,z)-g(r,m)].
\]
The first inequality uses the smaller gain at $t$, and the second uses convexity of $g(r,\cdot)$ and the definition of $m$. This holds at each $v_{-i}$, so independence implies that pooling weakly lowers $D$. It preserves the mean and strictly lowers the second moment, a contradiction.

The same choice of minimizer gives the stated bounds. Suppose that $z:=s_i(t)<\underline v_i$ at some report $t$. Since $z<\underline v_i\le t$, mean preservation gives a report $u$ with $y:=s_i(u)>u$, so that $z<u<y$. Raise the score at $t$ by $\alpha>0$ and lower the score at $u$ by $\beta>0$, where $f_i(t)\alpha=f_i(u)\beta$ preserves the mean, and take both small enough that $z+\alpha\le y-\beta$ and $y-\beta\ge u$. Fix $v_{-i}$. At $u$ the checking option in \eqref{eq:str-H} is slack before and after the change, because $A(y-\beta)\ge A(u)>A(u)-c_i$, so the maximum weight falls by exactly $A(y)-A(y-\beta)$. At $t$ it rises by at most $A(z+\alpha)-A(z)$. The two intervals are ordered and $f_i(t)\alpha=f_i(u)\beta$, so convexity of $A$ gives
\[
 f_i(t)[A(z+\alpha)-A(z)]\le f_i(u)[A(y)-A(y-\beta)].
\]
By independence, the transfer weakly lowers $D$. It preserves the mean and strictly lowers the second moment, a contradiction. Hence every score is at least $\underline v_i$. If a score exceeds $\bar v_i$, mean preservation gives another score below $\bar v_i$. Lower the former and raise the latter, preserving their weighted mean and keeping them on opposite sides of $\bar v_i$. Above $\bar v_i$, \eqref{eq:str-H} equals $A(z)$, while below $\bar v_i$ the gain from raising a score is at most the increase in $A$. By convexity of $A$, its secant slope on the lower interval is at most its secant slope on the upper interval. Thus this transfer also weakly lowers $D$ and strictly lowers the second moment.
\end{proof}

\noindent\textit{Step 5: Characterization on finite supports.}

A mechanism can fall short of $D(s)$ in \eqref{eq:identity} in two ways: by taking the worse checking decision on some match, or by choosing an assignment whose total weight falls short of $\Phi(v;s)$.

Fix any optimal BIC mechanism $x$ and any minimizing score profile $s$. By Lemma~\ref{prop:constant}, $B_i(r)=b_i$ at every report, so \eqref{eq:identity} applies. Step~3 gives $W(x)=W^*=D(s)$. The two losses are nonnegative and their sum has expectation zero. Since every profile has positive probability, $x$ assigns positive probability only to weight maximizers for $s$ at every profile.

Conversely, if a BIC mechanism has guarantees and chooses weight maximizers for some $s\in\calS$, then \eqref{eq:identity} gives $W(x)=D(s)$. Since $W(x)\le W^*\le D(s)$, the mechanism is optimal and its scores minimize $D$. This proves the characterization on finite supports, with a bounded, nondecreasing choice of scores by Step~4.

\noindent\textit{Step 6: Extension to general bounded distributions.}

For general bounded distributions, possibly with atoms, we use each finite approximation to bound welfare from both sides. Its optimal mechanism will give a lower bound on $W^*$, and its scores will give an upper bound. Fix $h>0$. Partition each value range into intervals of length at most $h$ and replace each positive-probability interval by its conditional mean. Write $\nu_i^h(r)$ for the representative at report $r$. On a zero-probability interval use the nearest representative to its left, or the first representative if none lies to its left. Then $\nu_i^h$ is nondecreasing, $\E[\nu_i^h(v_i)]=\E[v_i]$, and $|\nu_i^h(v_i)-v_i|\le h$ almost surely.

Let $W_h^*$ be optimal welfare in the finite problem in which each $v_i$ is replaced by $\nu_i^h(v_i)$. By Steps~3--5, this problem has an optimal mechanism with guarantees $b^h$ and nondecreasing minimizing scores in $[\underline v_i,\bar v_i]$, because every representative lies in this interval. Let $x^h$ and $s^h$ be their extensions to the original reports, evaluated at the representatives, where $x^h$ checks the original report whenever the finite rule calls for a check.

\begin{lemma}[Finite approximation]\label{lem:finite-approx}
Extending any finite BIC mechanism as above yields a BIC mechanism with the same welfare. In particular, $x^h$ is BIC, has guarantees $b^h$ at every report, and attains $W(x^h)=W_h^*$. The extended scores satisfy $s^h\in\calS$ and $D(s^h)\le W_h^*+hQ$, where $Q:=\sum_kq_k$. Consequently,
\[
 W_h^*\le W^*\le W_h^*+hQ.
\]
\end{lemma}

\begin{proof}%[Proof of Lemma~\ref{lem:finite-approx}]
By independence, each report inherits the interim qualities of its representative, so BIC holds even for reports sharing a representative, and each agent's conditional mean value given the representative profile is his representative, so welfare is unchanged. For $x^h$, interim unchecked quality is the finite guarantee $b_i^h$ at every report. The extended scores preserve the original means. Unchecked weights are unchanged, and each checked weight changes by at most $hq_k$ almost surely. Every assignment uses each item once, so its weight and the maximum weight change by at most $hQ$. Step~2 and finite duality now give
\[
 W_h^*=W(x^h)\le W^*\le D(s^h)\le W_h^*+hQ.\qedhere
\]
\end{proof}

By Lemma~\ref{lem:finite-approx}, the gap between the two bounds vanishes as $h\downarrow0$. Fix a sequence $h_m\downarrow0$; every limit below is taken along this sequence or one of its subsequences, and we keep writing $h$ for its terms. To apply the equality argument from Step~5, we still need a mechanism and scores that attain this common limit on the original supports.

\textit{Optimal scores.} By Step~4, the extended scores are nondecreasing and lie in the same fixed intervals $[\underline v_i,\bar v_i]$ for every $h$. By Helly's selection theorem, a subsequence converges for each agent at every continuity point of a nondecreasing limit. A diagonal subsequence also converges at the countably many remaining points, so the pointwise limit $s$ is defined everywhere, takes values in the same intervals, and is nondecreasing. By dominated convergence it preserves the means, and $D(s)=\lim_{h\to 0} D(s^h)=W^*$ since $\Phi$ is a maximum over finitely many assignment and checking decisions. 

\textit{An optimal mechanism.} Take a further subsequence along which $b^h\to b$ and $x^h$ converges weakly to $x$ in $L^2(F)^{2n^2}$, viewing $x=(x^0,x^1)$ as $2n^2$ square-integrable functions of the profile $v\sim F$. Such a subsequence exists because the probabilities and guarantees are bounded, and bounded sequences in a Hilbert space have weakly convergent subsequences. The functions that satisfy nonnegativity and the assignment equalities almost surely form a convex and norm-closed set, which is therefore weakly closed. Hence $x$ is feasible almost surely. For each $i$ and each test function $u\in L^2(F_i)$,
\[
 \E\Big[u(v_i)\sum_k q_k x^0_{ik}(v)\Big]
 =\lim_{h\to 0} \E\big[u(v_i)b_i^h\big]=\E\big[u(v_i)b_i\big].
\]
Thus $B_i(v_i)=b_i$ almost surely, so $x$ has guarantees $b$. Welfare is a continuous linear functional of $x$ because values and checking costs are bounded, so $W(x)=\lim_{h\to 0}  W(x^h)=W^*$.

\textit{BIC at every report.} The limit $x$ gives $B_i(r)=b_i$ only for $F_i$-almost every report, whereas \eqref{eq:BIC} must hold at every report, so we adjust $x$ on a null set. Choose jointly Borel measurable representatives of $x$ and use a fixed feasible assignment on any profiles where feasibility fails. For each $i$, map all reports where the resulting $B_i(r)$ differs from $b_i$ to one report where equality holds, leaving all other reports fixed. Denote this map by $\sigma_i$ and use the rule $\tilde x(r)=x(\sigma_1(r_1),\ldots,\sigma_n(r_n))$, checking the original reports. Each $\sigma_j$ preserves $F_j$, so independence gives $B_i^{\tilde x}(r)=B_i^x(\sigma_i(r))=b_i$ at every report. This rule is BIC by Lemma~\ref{prop:constant} and agrees with $x$ almost surely.

\textit{Characterization.} With both optima attained, the argument of Step~5 gives the characterization almost surely. In any optimal BIC mechanism, unchecked quality is constant almost surely by Lemma~\ref{prop:constant}, and the expected losses from checking and assignment vanish for every minimizing score profile. Conversely, a BIC mechanism satisfying \eqref{eq:cic} and choosing weight maximizers almost surely attains the score bound. This proves Theorem~\ref{thm:dual}.

\subsection{Proofs of Example~\ref{ex:three-values} and Proposition~\ref{prop:distortion}}\label{app:three-values}

There are three agents with i.i.d.~values uniform on $\{2,3,4\}$, qualities $(1,1/3,0)$, and checking cost $1/4$. Write $L=2$, $M=3$, and $H=4$ (this $M$ is unrelated to the number of high reports in Section~\ref{sec:binary-analysis}). A string such as $LMH$ denotes an unordered profile in Example~\ref{ex:three-values}. The constructed mechanisms break ties among equal reports uniformly; the optimality bounds and necessity arguments allow asymmetric treatment.

\begin{proof}[Proof of Example~\ref{ex:three-values}]

\textit{Efficient benchmark.} As a benchmark, assign the premium and basic items efficiently: the premium item goes to the largest value and the basic item to the median value. The largest value is $L$, $M$, or $H$ with probabilities $1/27$, $7/27$, and $19/27$, and the median with probabilities $7/27$, $13/27$, and $7/27$. Each value has expected count one, so its aggregate and interim quantities coincide. In increasing order of report, the interim premium probabilities and total qualities are
\[
(1,7,19)/27\qquad\text{and}\qquad(10/81,34/81,64/81).
\]

\textit{Incentives and welfare.} Let $\rho$ be the probability of giving the basic item to the low report whenever the remaining reports are low and middle. This occurs at $LMM$ and $LMH$, with probabilities $1/9$ and $2/9$. Relative to efficient assignment, the quality transferred from middle to low reports is
\[
d=\left(\frac19+\frac29\right)\frac{\rho}{3}=\frac{\rho}{9}.
\]
Low reports are unchecked, and middle reports are checked whenever they receive premium. Equating their unchecked qualities gives $10/81+d=34/81-d-7/27$. Thus $d=1/54$, $\rho=1/6$, and the common unchecked quality is $23/162$. A high report can receive the same guarantee by checking its premium assignment with probability
\[
\frac{64/81-23/162}{19/27}=\frac{35}{38}.
\]
These lotteries give the following interim quantities, with the agent index on $T$ and $B$ omitted by symmetry.
\[
\begin{array}{c|ccc}
\text{Report}&L&M&H\\ \hline
T&23/162&65/162&64/81\\
\text{checking probability}&0&7/27&35/54
\end{array}
\]

A check costs $1/4$ and always falls on a premium item of quality one. Subtracting the last row from the preceding row gives $B(r)=23/162$ for all three reports, which implies \eqref{eq:BIC} by Lemma~\ref{prop:constant}. Weighting total quality by value gives allocative surplus $251/54$. The checking probabilities sum to $49/54$, so $W(x)=251/54-(1/4)(49/54)=955/216$.

\textit{Optimality.} We have already shown in Section~\ref{sec:distortions} that the prescribed outcomes are weight maximizers for $s(2)=s(3)=21/8$ and $s(4)=15/4$. Since the mechanism also has guarantees, Theorem~\ref{thm:dual} gives $W(x)=W^*$.

\textit{Comparison with efficient assignment.} To verify the comparison with efficient assignment in Section~\ref{sec:distortions}, start with any efficient BIC mechanism. Apply Lemma~\ref{prop:constant} to make unchecked quality constant across reports without increasing expected checks, then symmetrize the mechanism. Its common guarantee is at most the low value's interim quality $10/81$. A middle report therefore requires at least $24/81=8/27$ units of checked quality, while its premium probability is only $7/27$. Even using all these premium checks, the remaining $1/27$ units require $1/9$ basic checks. A high report requires at least $54/81=2/3$ units of checked quality and hence at least $2/3$ checks. Since each value has expected count one, total checks are at least $10/27+2/3=28/27$. Efficient assignment thus costs at least $(1/4)(28/27)=7/27$ in checks. Its first-best allocative surplus is $(2\cdot10+3\cdot34+4\cdot64)/81=14/3$, so even its best BIC implementation falls short of $955/216$.
\end{proof}

\begin{proof}[Proof of Proposition~\ref{prop:distortion}]

Fix any optimal mechanism, allowing different treatment of different agents. The scores used above attain $D(s)=W^*$. Every report profile has positive probability, so Theorem~\ref{thm:dual} requires the mechanism to choose weight maximizers at every profile and to give each agent $B_i(r)=b_i$ at every report. Write $\Theta_t$ and $U_t$ for the ex ante total and unchecked quality assigned to agents of value $t$, summed over agents. Since each agent has probability $1/3$ of each value,
\[
U_L=U_M=U_H=\frac13\sum_i b_i,
\]
regardless of the $b_i$. By the arguments in Section~\ref{sec:distortions}, every weight maximizer gives the premium item to a highest report and the basic item to any remaining high report, so at each profile the aggregate quality going to high reports is the same as under efficient assignment. Low reports are never checked, and middle reports are checked exactly when they receive the premium item, an event of probability $(2/3)^3-(1/3)^3=7/27$. Since total quality is $Q=4/3$,
\[
\Theta_H=\frac{64}{81},\qquad \Theta_L+\Theta_M=\frac{44}{81},
\qquad U_L=\Theta_L,\qquad U_M=\Theta_M-\frac7{27}.
\]
Hence $\Theta_L=\Theta_M-7/27=23/162$. Relative to efficient assignment, every optimum transfers $23/162-10/81=1/54$ of aggregate quality from middle to low values.

It remains to show that this transfer requires a lottery. If the total quality going to low reports were deterministic at each of the 27 equally likely report profiles, it would be a multiple of $1/3$ at each profile, since every quality is a multiple of $1/3$. Its expectation would then be a multiple of $1/81$, whereas $81\Theta_L=23/2$. At some profile the lottery must therefore change the quality going to low reports. By weight maximization, the only randomization that changes this quality is who receives the basic item at an ordering of $LMM$ or $LMH$, where low and middle reports remain after premium assignment. This argument permits arbitrary asymmetric treatment and randomized checks. In a symmetric optimum, if $a$ and $b$ are the respective probabilities of giving basic to low at those two profiles, the required transfer is $(a+2b)/27=1/54$. Example~\ref{ex:three-values} takes $a=b=1/6$.

Finally, we show that checking must be non-monotone. By weight maximization, a high report can be checked only when it receives the premium item, which has quality one. Since $U_H=U_L=\Theta_L=23/162$, the expected number of checks of high reports is $\Theta_H-U_H=35/54$, below the probability $19/27$ that the premium item goes to a high report. Hence some agent, when he reports high and receives the premium item, is checked with probability strictly below one. The same agent is checked with probability one when he reports middle and receives the premium item, which occurs with positive probability because he receives it whenever both opponents report low.
\end{proof}

\subsection{Proof of Proposition~\ref{thm:expost-gap}}\label{app:expost}

We prove Proposition~\ref{thm:expost-gap} by constructing an optimal ex post incentive compatible mechanism, whose welfare matches an upper bound on the welfare of every EPIC mechanism. We first establish conditional versions of Lemmas~\ref{prop:constant} and~\ref{lem:identity} by holding opponents' reports fixed as in \eqref{eq:EPIC}.

\begin{lemma}[Conditional normalization and an ex post bound]\label{online:lem:expostdual}
Suppose each $V_i$ is finite.
\begin{enumerate}[label=(\alph*)]
\item Every mechanism satisfying \eqref{eq:EPIC} can be replaced, with the same total assignment and weakly fewer checks, by one satisfying
\[
B_i(r\mid v_{-i})=b_i(v_{-i}):=\min_{r'\in V_i}T_i(r'\mid v_{-i})
\qquad\text{for all }i,r,v_{-i}.
\]
Conversely, report-independent $B_i(\cdot\mid v_{-i})$ implies \eqref{eq:EPIC}.
\item For any conditional scores $s_i(\cdot;v_{-i}):V_i\to\R$ satisfying
$\E_{v_i}[s_i(v_i;v_{-i})]=\E[v_i]$ for every $i,v_{-i}$, define
\[
\Phi_{\mathrm{EPIC}}(v;s)=
\max_{\mu\in\calM}\sum_i
\max\{q_{\mu(i)}s_i(v_i;v_{-i}),\ q_{\mu(i)}v_i-c_i\}.
\]

Then $W_{\mathrm{EP}}^*\le\E[\Phi_{\mathrm{EPIC}}(v;s)]$. A mechanism with report-independent conditional unchecked quality that chooses a lottery over outcomes attaining $\Phi_{\mathrm{EPIC}}(v;s)$ at every profile attains this bound.
\end{enumerate}
\end{lemma}

\begin{proof}
For part (a), \eqref{eq:EPIC} gives $B_i(r\mid v_{-i})\le b_i(v_{-i})\le T_i(r\mid v_{-i})$. Apply the cancellation of checks from Lemma~\ref{prop:constant} at each opponents' profile until $B_i=b_i$. The converse follows from $T_i\ge B_i$.

For part (b), normalize any ex post incentive compatible mechanism as in part (a) and repeat the proof of Lemma~\ref{lem:identity} at each $v_{-i}$: conditional mean preservation gives $\E_{v_i}[(v_i-s_i(v_i;v_{-i}))b_i(v_{-i})]=0$, so replacing values by scores on unchecked assignments leaves welfare unchanged, and maximizing the resulting weights gives the bound. Equality holds under the stated conditions.
\end{proof}

\begin{proof}[Proof of Proposition~\ref{thm:expost-gap}]

\textit{Origin of the two lotteries.} Let $a$ and $b$ be the probabilities that the low report receives the basic item at $LMM$ and at $LMH$, and leave basic recipients unchecked at these profiles and at $MMM$ and $MMH$. By \eqref{eq:EPIC}, against given opponents the total quality of a low report must be at least the unchecked quality of any other report. Against opponents $MM$ this requires $a/3\ge1/9$, because a middle report receives the basic item with probability $1/3$ at $MMM$. Against opponents $MH$ it requires $b/3\ge1/6$, because a middle report ties for the basic item at $MMH$. The candidate below uses the smallest such distortions, $a=1/3$ and $b=1/2$.

\textit{A candidate EPIC mechanism.} Assign the premium item to a highest report, breaking ties uniformly. Assign the basic item efficiently except at $LMM$, where the low report receives it with probability $1/3$, and at $LMH$, where the low and middle reports receive it with equal probability. Use the checking probabilities in the table below for the two recipients. Leave the agent assigned zero quality unchecked. The table also lists each unordered profile's probability and the maximum weight $\Phi_{\mathrm{EPIC}}$ used for the upper bound.

\begin{center}
\begin{tabular}{@{}ccccc@{}}
\toprule
Profile & \shortstack{Premium checking\\probability} & \shortstack{Basic checking\\probability} & $27\PP(\text{profile})$
& $\Phi_{\mathrm{EPIC}}$\\
\midrule
$LLL$ & $0$ & $0$ & $1$ & $10/3$\\
$LLM$ & $5/9$ & $0$ & $3$ & $43/12$\\
$LLH$ & $5/9$ & $0$ & $3$ & $55/12$\\
$LMM$ & $8/9$ & $0$ & $3$ & $11/3$\\
$LMH$ & $5/6$ & $0$ & $6$ & $14/3$\\
$LHH$ & $1$ & $0$ & $3$ & $5$\\
$MMM$ & $1$ & $0$ & $1$ & $43/12$\\
$MMH$ & $8/9$ & $0$ & $3$ & $14/3$\\
$MHH$ & $1$ & $0$ & $3$ & $59/12$\\
$HHH$ & $1$ & $1$ & $1$ & $29/6$\\
\bottomrule
\end{tabular}
\end{center}

\textit{Ex post incentives.} For instance, against opponents $MH$, a low report has a one-half chance of the unchecked basic item at $LMH$. A middle report ties for basic at $MMH$, and a high report gets basic whenever the other high report gets premium at $MHH$. All three reports thus give unchecked quality $(1/2)(1/3)=1/6$. Applying the same calculation to each pair of opponents gives
\[
\begin{array}{c|cccccc}
\text{Opponents}&LL&LM&LH&MM&MH&HH\\ \hline
B(r\mid v_{-i})&4/9&1/6&1/6&1/9&1/6&0
\end{array}
\qquad\text{for every }r\in\{L,M,H\}.
\]
Report independence establishes ex post incentive compatibility by Lemma~\ref{online:lem:expostdual}(a).

\textit{Welfare.} Efficient assignment gives expected allocative surplus $14/3$. The only losses come from giving the basic item to a low report ahead of a middle report at $LMM$ and $LMH$. The resulting allocative surplus is
\[
\frac{14}{3}-\frac19\frac13\frac13-\frac29\frac12\frac13
=\frac{374}{81}.
\]
The table gives expected checks $68/81$, so net welfare is
\[
\frac{374}{81}-\frac14\frac{68}{81}=\frac{119}{27}.
\]
\textit{Upper bound.} To prove optimality, use conditional scores $s(r;v_{-i})$ depending on the opponents' unordered reports:
\[
\begin{array}{c|ccc}
\text{Opponents}&s(L;v_{-i})&s(M;v_{-i})&s(H;v_{-i})\\ \hline
LL,\ LM,\ LH&5/2&11/4&15/4\\
MM&11/4&5/2&15/4\\
MH&11/4&11/4&7/2\\
HH&11/4&3&13/4
\end{array}
\]
Each row has mean $3$. The last column of the table above gives the maximal weights under these scores. Comparing the six assignments at each profile gives $\Phi_{\mathrm{EPIC}}$. Since the zero-quality item has weight zero, $\Phi_{\mathrm{EPIC}}(v;s)=\max_i\{w_{i1}+\max_{j\ne i}w_{j2}\}$, where $w_{ik}$ is the weight of assigning item $k$ to agent $i$ under these conditional scores. For example, at $LMH$ the high report has premium weight $15/4$ and either remaining report has basic weight $11/12$. Giving premium to either other report yields at most $11/4+5/4=4$. Thus $\Phi_{\mathrm{EPIC}}=14/3$ at $LMH$. The other rows use the same comparison.
The table and Lemma~\ref{online:lem:expostdual}(b) then give the matching upper bound
\[
W_{\mathrm{EP}}^*\le\E[\Phi_{\mathrm{EPIC}}(v;s)]=\frac{119}{27}.
\]
Hence the candidate mechanism is an optimal EPIC mechanism.

\textit{Comparison.} Relative to this EPIC optimum, Example~\ref{ex:three-values} gains $251/54-374/81=5/162$ in allocative surplus and uses $49/54-68/81=11/162$ additional checks. Subtracting their cost gives the welfare difference in \eqref{eq:expost-gap}, $5/162-(1/4)(11/162)=1/72$.
\end{proof}

\subsection{Ex post implementation with two quality tiers}\label{app:positive}

We prove the last claim in Section~\ref{sec:positive} by constructing an optimal score-based matching mechanism that satisfies \eqref{eq:EPIC}. Values are independent, and value distributions as well as checking costs may differ across agents. There are $k_H$ premium items of quality $q_H$ and $n-k_H$ basic items of quality $q_L$, where $1\le k_H<n$ and $0\le q_L<q_H$; a basic item represents exclusion when $q_L=0$.

For each agent $i$, define a cutoff $t_i^*$ by
\begin{equation}\label{online:eq:reservation}
\E[(t_i^*-v_i)^+]=c_i/q_H,
\end{equation}
and let $s_i(r_i)=\max\{r_i,t_i^*\}-c_i/q_H$. Fix a priority order to break ties. Let $N_H(r)$ be the agents with the $k_H$ highest scores at report profile $r$; we call them \emph{selected}. Call a selected agent \emph{pivotal} if lowering his score to its floor $t_i^*-c_i/q_H$ would remove him from $N_H(r)$ with opponents' reports and the priority order fixed.

Give premium items to $N_H(r)$ and basic items to the remaining agents. Check each pivotal premium recipient with probability $1-q_L/q_H$. All other recipients receive their items unchecked. A pivotal recipient is thus left with unchecked quality $q_L$, the same as from an unchecked basic item, so checking removes only the increment in unchecked quality from moving into the premium tier.

\begin{proposition}[Ex post implementation with two quality tiers]\label{prop:two-tier-epic}
The mechanism above is an optimal BIC mechanism and satisfies \eqref{eq:EPIC}. Hence $W_{\mathrm{EP}}^*=W^*$.
\end{proposition}

We first show that the mechanism maximizes total weight, then establish its ex post incentives.

\begin{proof}[Proof of Proposition~\ref{prop:two-tier-epic}]
The map $r\mapsto\E[(r-v_i)^+]$ is continuous and strictly increasing from zero to infinity above the essential infimum of $v_i$, so \eqref{online:eq:reservation} has a unique solution. The resulting scores preserve means:
\[
\E[s_i(v_i)]=\E[v_i]+\E[(t_i^*-v_i)^+]-c_i/q_H=\E[v_i].
\]
For any report $t\in V_i$ and either quality $q\in\{q_H,q_L\}$,
\[
qt-c_i\le q(t-c_i/q_H)\le q\,s_i(t).
\]

At $q_L$ the first inequality is strict. At $q_H$ both terms tie whenever $t\ge t_i^*$. It follows that
\[
\Phi(v;s)=q_L\sum_i s_i(v_i)+(q_H-q_L)\sum_{i\in N_H(v)}s_i(v_i).
\]

Assigning premium items to the highest scores therefore maximizes total weight. Every pivotal recipient has reported above $t_i^*$, since lowering a score that is already at its floor changes nothing, so both checking decisions used by the mechanism maximize his match weight.

To verify incentives, fix $i,v_{-i}$ and let $\chi_i(v_{-i})\in\{0,1\}$ indicate whether $i$ is selected when his score is at its floor. If $\chi_i=1$, he is selected and not pivotal at every report, so he receives an unchecked premium item. If $\chi_i=0$, he is pivotal whenever he is selected, so he receives either an unchecked basic item or a premium item whose check he escapes with probability $q_L/q_H$. Thus
\[
B_i(r\mid v_{-i})=q_L+(q_H-q_L)\chi_i(v_{-i})
\qquad\text{for every }r\in V_i.
\]

Unchecked quality is therefore constant across own reports even conditional on $v_{-i}$, which gives \eqref{eq:EPIC}, since $T_i(r\mid v_{-i})\ge B_i(r\mid v_{-i})=B_i(r'\mid v_{-i})$. Averaging over $v_{-i}$ gives \eqref{eq:cic}. Theorem~\ref{thm:dual} establishes Bayesian optimality, so $W_{\mathrm{EP}}^*=W^*$. 
\end{proof}

\section{Binary values and comparative statics}\label{app:binary-results}

\subsection{Proof of Theorem~\ref{thm:binary}}\label{app:binary}\label{app:binary-construction}\label{app:binary-mixing}

By the ``if'' direction of Theorem~\ref{thm:dual}, it suffices that the rule in each case choose weight maximizers for some mean-preserving scores $s\in \calS$ and give both reports the same unchecked quality. Lemmas~\ref{lem:requirement}--\ref{lem:residual} establish the second property for cases~(1) and~(2); the proof of the theorem then verifies the first.

Use the binary environment and cutoffs from Section~\ref{sec:binary}; recall that $M\sim\mathrm{Bin}(n,p)$ is the number of high values. Write
\[
A_k=\PP(M\ge k),\qquad \psi_k=\frac{A_k-p}{1-p}.
\]

Under efficient assignment, item $k$ goes to a high report with probability $A_k$. By symmetry the interim probabilities of receiving it are $A_k/(np)$ for a high report and $(1-A_k)/(n(1-p))$ for a low report. Write $T$ for interim total quality under this assignment and $Q_0:=\sum_kq_k(1-A_k)$ for the expected total quality going to low reports, so that $npT(v_H)=Q-Q_0$ and $n(1-p)T(v_L)=Q_0$. Checking all high-report recipients through rank $j$ supplies expected checked quality $C_j=\sum_{k\le j}q_kA_k$, with $C_0=0$.

\begin{lemma}[Checking requirement]\label{lem:requirement}
Under efficient assignment with low reports unchecked, \eqref{eq:BIC} requires expected total checked quality of at least
\begin{equation}\label{eq:Ridentity}
\Delta:=np[T(v_H)-T(v_L)]=Q-\frac{Q_0}{1-p}=\sum_kq_k\psi_k.
\end{equation}
If $\Delta>0$, the checks in case~(1), with $\Delta$ in place of $R$, attain $\Delta$ at least cost and give $B(v_H)=B(v_L)$. Hence $R=\Delta\ge0$, with equality only if all qualities are equal.
\end{lemma}

\begin{proof}%[Proof of Lemma~\ref{lem:requirement}]
When low reports are unchecked, \eqref{eq:BIC} requires a high report to receive at least $T(v_H)-T(v_L)$ units of checked quality in expectation, because his unchecked quality cannot exceed $B(v_L)=T(v_L)$. Summing over the $np$ expected high reports, the expected total checked quality is at least $\Delta$.
Since $C_n=Q-Q_0\ge\Delta$, checking every high-report recipient would suffice.

When $\Delta>0$, let $\hat k$ be the first rank with $C_{\hat k}\ge\Delta$, and check high-report recipients with probability one at ranks $k<\hat k$ and with probability $\alpha$ (with $\Delta$ in place of $R$) at rank $\hat k$. Since $q_{\hat k}A_{\hat k}>0$, $\alpha\in(0,1]$. By symmetry, each high report receives checked quality $T(v_H)-T(v_L)$, so $B(v_H)=B(v_L)$. These checks attain the requirement at least cost. Indeed, if $e_k$ is the expected number of high-report checks on item $k$, then $0\le e_k\le A_k$ and the checked quality is $\sum_kq_ke_k$. For a given number of checks, filling these capacities in descending order of $q_k$ yields the most checked quality. Hence $R=\Delta$, and the cutoff and probability are those of Section~\ref{sec:binary}.

Finally, since $A_k-A_{k+1}=\PP(M=k)>0$ for $k<n$ and $\sum_kA_k=np$,
\[
R=\frac{1}{n(1-p)}\sum_{k<\ell}(q_k-q_\ell)(A_k-A_\ell)\ge0.
\]
Every term is nonnegative, and equality holds exactly when all qualities are equal.
\end{proof}

\begin{lemma}[Unchecked quality by report]\label{lem:accounting}

Let $U_H$ be the expected total unchecked quality assigned to high reports and $U$ the expected total unchecked quality assigned to all agents. Report-independent unchecked quality implies $U_H=pU$. The converse holds for a symmetric mechanism. With efficient assignment, low reports unchecked, and expected checked quality $X$, one has $U_H-pU=(1-p)(R-X)$.
\end{lemma}

\begin{proof}

Conditioning on each agent's value gives $U_H=p\sum_i B_i(v_H)$ and $U-U_H=(1-p)\sum_i B_i(v_L)$. Hence
\[
U_H-pU=p(1-p)\sum_i\bigl[B_i(v_H)-B_i(v_L)\bigr].
\]
Under symmetry all the summands are equal, which gives the converse. Under efficient assignment with unchecked low reports, $U=Q-X$ and $U_H=Q-Q_0-X$. Substitution from \eqref{eq:Ridentity}, with $R=\Delta$ by Lemma~\ref{lem:requirement}, gives the last identity.
\end{proof}

The next lemma makes precise the mixing argument of Section~\ref{sec:binary}: efficient and uniform assignment of the residual pool leave high reports with too much and with weakly too little unchecked quality, respectively, so a lottery between them equalizes it.

\begin{lemma}[Residual lottery]\label{lem:residual}
In case~(2), some probability $\omega\in(0,1]$, depending only on the primitives, makes $B(v_H)=B(v_L)$ when the residual pool is assigned uniformly with probability $\omega$ and efficiently otherwise.
\end{lemma}

\begin{proof}%[Proof of Lemma~\ref{lem:residual}]
Let $j=\hat k'=\#\{k:q_k\tau>c\}$. In case (2), $1\le j<\hat k$, so $C_j<R$ and $n-j>0$. Under either residual rule, the first $\min\{M,j\}$ items go to high reports and are checked, so their expected checked quality is $C_j$. This leaves $U=Q-C_j$ units of unchecked quality in expectation. Write $U_H^{\mathrm{eff}}$ and $U_H^{\mathrm{unif}}$ for $U_H$ under efficient and uniform residual assignment, respectively. Then
\[
U_H^{\mathrm{eff}}=\sum_{k>j}q_kA_k,\qquad
U_H^{\mathrm{unif}}=\frac{\sum_{k>j}q_k}{n-j}
\left(np-\sum_{k\le j}A_k\right).
\]

Under uniform residual assignment, a high report remains in the pool only if $M>j$. In that event each of the $M-j$ remaining high reports receives the average quality of items $j+1,\ldots,n$ in expectation. The displayed formula follows from $\E[(M-j)^+]=np-\sum_{k\le j}A_k$.

Under efficient residual assignment the whole assignment is efficient. Lemma~\ref{lem:accounting} gives $U_H^{\mathrm{eff}}-pU=(1-p)(R-C_j)>0$. For uniform residual assignment, fix the number $m$ of high opponents. When $m<j$, a high report receives one of the first $j$ items and is checked, so its unchecked quality is zero. When $m\ge j$, a low report enters the pool for sure, while a high report enters with probability $(m+1-j)/(m+1)$. Conditional on entry, either report receives the same average quality of items $j+1,\ldots,n$. Thus $B(v_H)\le B(v_L)$ under this rule, or $U_H^{\mathrm{unif}}\le pU$.

Choose uniform residual assignment with probability
\[
\omega=\frac{U_H^{\mathrm{eff}}-pU}
                   {U_H^{\mathrm{eff}}-U_H^{\mathrm{unif}}},
\]
and efficient residual assignment with probability $1-\omega$. The inequalities above give a positive denominator and $0<\omega\le1$. By linearity, the mixture gives $U_H=pU$, so Lemma~\ref{lem:accounting} yields $B(v_H)=B(v_L)$.
\end{proof}

\begin{proof}[Proof of Theorem~\ref{thm:binary}]
By Theorem~\ref{thm:dual}, it suffices to show that the rule in each case chooses weight maximizers for some mean-preserving scores and gives every agent a guarantee.

If $R=0$, all items have the same quality by Lemma~\ref{lem:requirement}. Every assignment then gives the same allocative surplus, and dispensing with checks attains the first best. For $R>0$, use the mean-preserving scores from Section~\ref{sec:binary},
\[
s(v_L)=v_L+\frac{p}{1-p}z,\qquad s(v_H)=v_H-z,\qquad 0\le z\le\tau.
\]
Since $s(v_L)\ge v_L$, a weight maximizer never checks a low report. For a high report assigned quality $q_k$, checking is strictly preferred exactly when $q_kz>c$.

\emph{Case (1).} Take $z=c/q_{\hat k}\le\tau$. As shown in Section~\ref{sec:binary}, the weight advantage of a high report is nondecreasing in item quality for this $z$. Efficient assignment therefore maximizes total weight. Every prescribed checking decision attains its match weight, including at the cutoff, where several ranks can share the same quality. 

By Lemma~\ref{lem:requirement}, these checks give equal unchecked quality at both reports. Theorem~\ref{thm:dual} proves optimality.

\emph{Case (2).} Take $z=\tau$, so both scores equal $\bar v$. Assigning quality $q_k$ to a checked high report adds $q_k\tau-c$ to the unchecked weight $q_k\bar v$. The maximum weights are therefore
\[
\Phi(v;s)=\vbar Q+\sum_{k\le\min\{M,\hat{k}'\}}(q_k\tau-c),\qquad
D(s)=\vbar Q+\sum_{k\le\hat{k}'}A_k(q_k\tau-c).
\]

The mechanism earns every positive gain by assigning the best $\min\{M,\hat k'\}$ items to high reports and checking them. Every remaining item has unchecked weight $q_k\bar v$ whoever receives it, so both residual assignments attain the same total weight, and the lottery of Lemma~\ref{lem:residual} equalizes unchecked quality. Theorem~\ref{thm:dual} again applies.

\emph{Case (3).} Keep $z=\tau$. If $c\ge q_1\tau$, no check increases weight. Uniform assignment without checks maximizes total weight and gives $B(v_H)=B(v_L)=Q/n$. This proves optimality also at $c=q_1\tau$.

\textit{Cost ties.} The other cost tie, $c=q_{\hat k}\tau<q_1\tau$, is covered by case (1). At that tie, checking high-report recipients only at ranks with $q_k\tau>c$ and using the residual lottery is also optimal, since $\hat k'<\hat k$ still gives $C_{\hat k'}<R$ and checks at equality have zero weight gain.
\end{proof}

\subsection{Expected checks in all optimal mechanisms}\label{app:two-tier-table}

Fix all primitives except $c$, and take $c$ in the interior of a cost regime in Table~\ref{tab:binary-regimes}. Throughout a neighborhood of $c$ the rule in the table remains optimal and has fixed allocative surplus and a fixed expected number $E$ of checks. Consider any other optimum at $c$, with $E'$ expected checks. Its incentive constraints are independent of $c$, so its welfare changes by $-hE'$ when $c$ changes by $h$. Hence, for every sufficiently small positive or negative $h$,
\[
W^*(c)-hE=W^*(c+h)\ge W^*(c)-hE'.
\]
Using both signs of $h$ gives $E=E'$. At a tie between two regimes, both adjacent rules are optimal, and the same comparison, with the adjacent rule on each side, shows that every optimal count lies between theirs. Conversely, every mixture of the two adjacent rules is BIC and optimal at the tie, so the optimal counts form exactly this interval. For example, if $S>0$ and $c=q_L\tau$, this interval is $[G_H,G_H+S/q_L]$, which explains the jumps in Figures~\ref{fig:quality} and~\ref{fig:probability}. At a cost tie the comparative statics below use the choice specified in the table.

\subsection{Welfare comparisons}\label{app:welfare}

The welfare claims in Propositions~\ref{prop:scarcity}--\ref{prop:distribution} hold beyond binary values and identical agents, so we prove them together here.

\begin{lemma}[Better items]\label{lem:better-items}
Fix checking costs $(c_i)_{i\in N}$ and independent bounded value distributions $(F_i)_{i\in N}$, and let $\underline v:=\min_i\underline v_i>0$. If the ordered quality vectors satisfy $q'_k\ge q_k$ at every rank, then
\begin{equation}\label{eq:general-welfare}
W^*(q')-W^*(q)\ge\underline v\sum_k(q'_k-q_k).
\end{equation}
\end{lemma}

\begin{proof}%[Proof of Lemma~\ref{lem:better-items}]
Write $D_q$ for the dual objective at qualities $q$. By Theorem~\ref{thm:dual}, there is a minimizing score profile $s'$ for $q'$ with $s'_i\ge\underline v_i\ge\underline v$ for every agent $i$. Increasing item $k$'s quality increases every outcome's weight by at least $\underline v(q'_k-q_k)$, since its slope is either the recipient's value or his unchecked score. Maximizing over outcomes and averaging gives
\[
W^*(q')=D_{q'}(s')\ge D_q(s')+\underline v\sum_k(q'_k-q_k)
\ge W^*(q)+\underline v\sum_k(q'_k-q_k).
\]
The last inequality holds because $s'\in\calS$, and $\calS$ does not depend on the qualities.
\end{proof}

\begin{lemma}[First-order stochastic improvements]\label{lem:fosd}
Suppose values are independent with bounded distributions $F=(F_i)_{i\in N}$, and let $\widetilde F=(\widetilde F_i)_{i\in N}$ be bounded distributions, again of independent values, such that $\widetilde F_i$ first-order stochastically dominates $F_i$ for every agent $i$. Holding the checking costs fixed, $W^*(\widetilde F)\ge W^*(F)$.
\end{lemma}

\begin{proof}
Fix an agent $i$. Let $\xi$ be uniform on $(0,1)$ and set $v=F_i^{-1}(\xi)$ and $\widetilde v=\widetilde F_i^{-1}(\xi)$. These values have distributions $F_i$ and $\widetilde F_i$, respectively, and first-order stochastic dominance gives $\widetilde v\ge v$ almost surely. Let $\kappa_i(\cdot\mid\widetilde r_i)$ be a version of the conditional distribution of $v$ given $\widetilde v=\widetilde r_i$ that is a probability measure on $V_i$ at every report $\widetilde r_i$; where the conditional distribution is not pinned down, any probability measure on $V_i$ will do. Start with any BIC mechanism $x$ under $F$ in which every agent has a guarantee $b_i$ at every report; by Lemma~\ref{prop:constant}, such mechanisms approach $W^*(F)$. At a report $\widetilde r_i$ in the new environment, independently draw an auxiliary report $r_i$ from $\kappa_i(\cdot\mid\widetilde r_i)$, then apply $x$ to the auxiliary reports. Whenever $x$ calls for checking, check the original report $\widetilde r_i$ against the agent's true value.

Under truthful reporting, the auxiliary values are independent with distributions $F_i$. Each report $\widetilde r_i$ in the new environment therefore gives interim unchecked quality $\E[B_i^x(r_i)\mid\widetilde r_i]=b_i$, also where $\kappa_i$ was chosen arbitrarily, since $x$ guarantees $b_i$ at every auxiliary report. The constructed mechanism is BIC, since truthful total quality is at least this common unchecked quality. Its assignments and expected checks have the same distribution as under $x$, and the realized allocative surplus weakly increases because $\widetilde v_i\ge v_i$ and all qualities are nonnegative. Consequently, its welfare is at least $W(x)$. Taking the supremum over $x$ proves $W^*(\widetilde F)\ge W^*(F)$.
\end{proof}

\subsection{Proof of Propositions~\ref{prop:scarcity}-\ref{prop:distribution}}\label{app:scarcity}\label{app:coverage}\label{app:distribution}

The proofs of Propositions~\ref{prop:scarcity}--\ref{prop:distribution} use the check counts in Table~\ref{tab:binary-regimes} and the following notations. Write $K=k_H+k_L$ and define
\begin{align*}
\Psi_H&=\sum_{k\le k_H}\psi_k,\qquad
\Psi_L=\sum_{k_H<k\le K}\psi_k=\frac{G_L-pk_L}{1-p},\\
\Gamma_H&=G_H-\Psi_H=\frac{p}{1-p}\E[(k_H-M)^+]>0.
\end{align*}
Then $R=q_H\Psi_H+q_L\Psi_L$ and $S=q_L\Psi_L-q_H\Gamma_H$. Thus $q_H\Psi_H$ and $q_L\Psi_L$ are the two tiers' contributions to $R$.

\begin{proof}[Proof of Proposition~\ref{prop:scarcity}]

Raising each basic item's quality by $\delta>0$, with $q_L+\delta<q_H$, increases optimal welfare by at least $v_Lk_L\delta>0$ by Lemma~\ref{lem:better-items} in Appendix~\ref{app:welfare}. If $c\ge q_H\tau$, uniform assignment gives $E=0$ at every $q_L$.

Suppose $c<q_H\tau$. Since $G_L=k_L\pi_L$, we have $\Psi_L=k_L(\pi_L-p)/(1-p)$. As $q_L$ varies, $\Psi_H,\Psi_L,G_H$, and $\Gamma_H$ are fixed. If $\pi_L\le p$, then $S=q_L\Psi_L-q_H\Gamma_H<0$. Regime A gives $E=R/q_H=\Psi_H+(q_L/q_H)\Psi_L$, which is nonincreasing in $q_L$ and is constant at $\pi_L=p$.

If $\pi_L>p$, then $S$ increases with $q_L$. In A the slope of $E$ is $\Psi_L/q_H>0$. In C, $E=G_H$ is constant. In B,
\[
E=G_H+\Psi_L-\frac{q_H\Gamma_H}{q_L},
\]
which increases with $q_L$. At $S=0$ the adjoining formulas agree. If $S>0$ when $q_L$ reaches $c/\tau$, the choice of B at equality raises $E$ from $G_H$ to $G_H+S/q_L$. Thus expected checks are nondecreasing over the entire interval.
\end{proof}

\begin{proof}[Proof of Proposition~\ref{prop:coverage}]
Replacing a zero-quality item by a basic item raises optimal welfare by at least $v_Lq_L>0$ by Lemma~\ref{lem:better-items} in Appendix~\ref{app:welfare}. For $c\ge q_H\tau$ expected checks remain zero. For $c<q_H\tau$, hold qualities, $G_H$, and $c$ fixed, and use the notations at the beginning of this Appendix.
%of Appendix~\ref{app:scarcity}. 
In regime A, $E=G_H+S/q_H$. For $S>0$ the relevant formula is $G_H+S/q_L$ in B or $G_H$ in C, according to the fixed comparison of $c$ with $q_L\tau$. Thus $E$ is continuous and nondecreasing in $S$, including at zero.

Adding a basic item at rank $K+1$, where $K<n$, leaves $G_H,\Gamma_H$ unchanged and changes $S$ by
\[
q_L\psi_{K+1}=q_L\frac{\PP(M>K)-p}{1-p}.
\]
Expected checks therefore weakly rise if $\PP(M>K)>p$, weakly fall if $\PP(M>K)<p$, and stay constant at equality. Since $\PP(M>K)$ strictly decreases with $K$, checks first weakly rise and then weakly fall. For the final addition, this probability is $p^n<p$.
\end{proof}

\begin{proof}[Proof of Proposition \ref{prop:distribution}]
The welfare claim follows from Lemma~\ref{lem:fosd} in Appendix~\ref{app:welfare}. The check comparisons use the formulas in Table~\ref{tab:binary-regimes} and the notations at the beginning of this Appendix.% of Appendix~\ref{app:scarcity}.

\noindent\textit{Part (i): Value levels.}
The quantities $R$, $S$, and $G_H$ depend only on qualities and $p$, so they do not change with $v_L$ or $v_H$. The rule depends on $v_L,v_H$ only through $c/\tau=c/[(1-p)(v_H-v_L)]$. As $\tau$ increases, the check counts in Table~\ref{tab:binary-regimes} move from $0$ to $R/q_H$ if $S\le0$, and from $0$ to $G_H$ to $G_H+S/q_L$ if $S>0$. Hence increasing $v_H$ weakly increases expected checks, and increasing $v_L$ weakly decreases them, with the choices at equality specified in the table. Adding $a$ to both values leaves incentives, $\tau$, and the rule unchanged. It adds $a\sum_kq_k=aQ$ to the welfare of every feasible mechanism, so optimal welfare rises by exactly that amount.

\noindent\textit{Part 2: The probability of a high value.}
For $1\le j\le n$ define
\[
G_j(p)=\E[\min\{M,j\}],\qquad
R_j(p)=\frac{G_j(p)-jp}{1-p}.
\]
Then $G_H=G_{k_H}$ and $R=(q_H-q_L)R_{k_H}+q_LR_K$. Equivalently, $\Psi_H=R_{k_H}$ and $\Psi_L=R_K-R_{k_H}$.

If $p_H\le0$, no checks are used for any $p\in(0,1)$. Otherwise, Table~\ref{tab:binary-regimes} gives, with $u(p):=R(p)/G_H(p)$,
\begin{equation}\label{eq:Ep}
E(p)=
\begin{cases}
G_H(p)\max\left\{\dfrac{u(p)}{q_H},\,1+\dfrac{u(p)-q_H}{q_L}\right\},&0<p\le p_L,\\[1ex]
G_H(p)\min\left\{\dfrac{u(p)}{q_H},\,1\right\},&\max\{0,p_L\}<p<p_H,\\[1ex]
0,&p\ge p_H.
\end{cases}
\end{equation}
The first interval is empty when $p_L\le0$. The maximum and minimum select regime A or B on the first interval and A or C on the second, so it suffices to show that $G_H$ and $u$ are nondecreasing in $p$.

Clearly $G_H$ is increasing in $p$. We show that $u=R/G_H$ is nondecreasing in $p$. For $m\in\{0,\ldots,n\}$, let
\[
d_j(m)=
\begin{cases}
\dfrac{m(n-j)}{n-m+1},&m\le j,\\[1ex]
j,&m>j.
\end{cases}
\]

To obtain $R_j(p)=\E[d_j(M)]$, write $R_j=G_j-\frac{p}{1-p}\E[(j-M)^+]$ and shift the second sum by one using
\[
\frac{p}{1-p}\PP(M=m-1)=\frac{m}{n-m+1}\PP(M=m),\qquad 1\le m\le n.
\]
For $j\ge k_H$, the ratio $d_j(m)/\min\{m,k_H\}$ is nondecreasing for $m\ge1$. Up to $k_H$ it equals $(n-j)/(n-m+1)$, then it equals $m(n-j)/[k_H(n-m+1)]$ up to $j$, and above $j$ it is $j/k_H$. These expressions are nondecreasing within each range and across the two boundaries.

\sloppy The ratio $R_j/G_H$ is the mean of these ratios under probabilities proportional to
$\min\{m,k_H\} \binom{n}{m}p^m(1-p)^{n-m}$, $m=1,\ldots,n$. These probabilities increase in monotone likelihood ratio order with $p$: for $p'>p$, their likelihood ratio is proportional to
$[p'(1-p)/(p(1-p'))]^m$, which increases with $m$. The mean of the nondecreasing ratios $d_j(m)/\min\{m,k_H\}$ therefore weakly rises. Thus $R_j/G_H$ is nondecreasing for $j\ge k_H$, and so is $u(p)=R(p)/G_H(p)$. 

Since $G_H$ is positive and nondecreasing and the maximum and minimum in \eqref{eq:Ep} are nondecreasing in $u$, expected checks are nondecreasing on both intervals. These expressions are continuous, including where $S=0$ changes the regime. At $p_L\in(0,1)$, they agree if $S(p_L)\le0$. If $S(p_L)>0$, crossing $p_L$ changes checks from $G_H+S/q_L$ to $G_H$, a downward jump of $S(p_L)/q_L$ that eliminates basic checks. At $p_H$, the mechanism uses no checks. This proves the stated structure.
\end{proof}

\paragraph{Calculations for Figure~\ref{fig:probability}.}
For $n=6$, qualities $(1,1/2,0,0,0,0)$, values $1,2$, and $c=3/8$,
\[
G_H(p)=1-(1-p)^6,\qquad
R(p)=\frac32\bigl[1-2(1-p)^4+(1-p)^5\bigr].
\]
The unique interior solution of $R(p)=G_H(p)$ is $p_0\simeq0.1762$, with $S=R-G_H\le0$ below $p_0$ and $S>0$ above it, and the cost thresholds are $p_L=1/4$ and $p_H=5/8$. Thus, by \eqref{eq:Ep}, the figure plots $E=R$ on $(0,p_0]$, $E=2R-G_H$ on $(p_0,1/4]$, $E=G_H$ on $(1/4,5/8)$, and $E=0$ on $[5/8,1)$.
The filled and open points in Figure~\ref{fig:probability} are $E(1/4)=4061/4096$ with right limit $3367/4096$, and $E(5/8)=0$ with left limit $261415/262144$.

\bibliographystyle{abbrvnat}
\bibliography{references}

\newpage
\setcounter{page}{1}

\begin{center}
	{\Large Supplemental Appendix for\\
		\vspace{2mm}
		%\textit{for} 
		%
		%\vspace{2mm}
		``\textbf{Vertical Assignment with Costly Verification}''
	}

\vspace{5mm}
{\large 
Gaoji Hu
\hspace{2cm} 
Yingkai Li
}
\end{center}

	\setcounter{equation}{0} 
	\renewcommand{\theequation}{C.\arabic{equation}}

\section{Computation and approximation}\label{sec:computation}

In the main text, Theorem~\ref{thm:dual} provides a general characterization of optimal BIC mechanisms. The results in Sections~\ref{sec:distortions} and~\ref{sec:expost} illustrate the complexity of these mechanisms. Optimality can require allocative distortions and lotteries, while an optimal checking rule need not be monotone in reports at a given quality. Restricting attention to EPIC mechanisms can also sacrifice welfare. These features make closed-form solutions difficult to derive in general.

We therefore turn to computational methods with finite value supports.\footnote{The numerical inputs are rational numbers. The bounds also depend polynomially on the number of digits used to represent these numbers; see Appendix~\ref{app:computation}.} Write $m_i=|V_i|$ and define the welfare scale
\[
 H=\max\{q_1\max_{i,v_i\in V_i}v_i,\ \max_i c_i\}.
\]
We begin with exact and approximate algorithms for finite supports. We then consider how to approximate bounded value distributions by finite ones.

To obtain an exact solution in a finite environment, we can directly solve a linear program that recovers optimal scores and lotteries jointly. Its running time is polynomial in $n$, the number of profiles $\prod_i m_i$, and the bit length of the rational inputs. Even with binary values, the full program has $2^n$ profiles.
%the computation time is $2^n$ even in binary value environments, 
With i.i.d.~values and common checking costs, we can instead index the program by the number of reports at each value. For a fixed number of distinct values, the resulting exact algorithm is polynomial in $n$ and the input length. Appendix~\ref{app:finite-computation} gives both programs. 

For general finite supports, the following approximation algorithm avoids enumerating the report profiles.

\begin{proposition}[General approximate computation]\label{thm:computation}
For every rational $\varepsilon\in(0,1)$, the algorithm returns a compact description of a randomized mechanism with expected welfare at least $W^*-\varepsilon H$. The mechanism satisfies BIC exactly, averaging over its private simulations and lottery. Both constructing the description and running the mechanism at a given report profile take expected time polynomial in the total bit length $L$ of the rational inputs (including $\varepsilon$), $n$, $\sum_i m_i$, and $1/\varepsilon$.
\end{proposition}

%The algorithm adjusts penalties on gains from misreporting, using simulated opponents' values. At each step, it chooses allocation and checking rules to maximize welfare net of these penalties. The mechanism mixes a uniform lottery over these rules with a small probability of uniform assignment and full checking. Simulations and the choice of rule use fresh private draws, independent of actual reports. Averaging over this lottery gives exact BIC; only welfare is approximated. Appendix~\ref{app:computation} gives the construction and bounds on computation time, together with an estimator of $W^*$ to the same additive accuracy.

For bounded value distributions, Lemma~\ref{lem:finite-approx} shows that replacing each value by the conditional mean of an interval of length at most $h$ lowers optimal welfare by at most $hQ$, where $Q=\sum_kq_k$, and that any finite BIC mechanism extends to the original reports with the same welfare. When the probabilities and conditional means of the discretized distribution are available as rational inputs, the algorithms above therefore apply at an additional welfare loss of at most $hQ$.

\subsection{Proof of Proposition~\ref{thm:computation}}\label{app:computation}

We prove the proposition in six steps: normalize the inputs, define the weighted assignment rules, construct their lottery, bound regret, verify incentives and welfare, and bound computation time.

The algorithm returns a randomized rule that can be executed at any reported profile. It uses multiplicative weights \citep{AHK2012} to put more weight on deviations that have been profitable in simulations. A small probability of uniform assignment with checking makes every incentive constraint hold exactly. The simulations are private draws of the mechanism. Appendix~\ref{app:finite-computation} gives the exact linear program for finite supports. For related reductions to optimization, see \citet{CDW2013}.

\noindent\textit{Step 1: Normalize the inputs.}
Let $f_i(u)>0$ be the probability of value $u\in V_i$. All numerical inputs are rational. Let $L$ be the total number of binary digits needed to represent the marginal distributions, values, qualities, costs, and accuracy parameter $\varepsilon\in(0,1)$. Write
\[
m_i=|V_i|,\qquad d=\sum_i m_i(m_i-1).
\]
Using the welfare scale $H$ from Section~\ref{sec:computation}, replace $(q_k,u,c_i)$ by $(q_k/q_1,q_1u/H,c_i/H)$. This divides utilities and welfare by $H$ without changing incentives. It suffices to prove the claim with $q_1=1$, values and costs in $(0,1]$, and additive error $\varepsilon$. We use the same notation for the normalized inputs and set $Q=\sum_kq_k$, so $1\le Q\le n$.

For a feasible rule $x$, which need not be BIC, define the gain in expected quality from reporting $r$ at value $u$ by
\[
g_{i,u,r}(x)=B_i^x(r)-T_i^x(u),\qquad u\ne r.
\]
BIC requires these $d$ quantities to be nonpositive; the same-report inequalities follow from $T_i^x(u)\ge B_i^x(u)$. If $d=0$, values are known, and efficient assignment without checks is exactly optimal. Henceforth suppose $d\ge1$ and index the constraints by $j=1,\ldots,d$. Write $g(x)$ for the vector of these $d$ gains. Add a coordinate $j=0$ with $g_0(x)=0$ for unused penalty budget.

\noindent\textit{Step 2: Define the assignment rules.}
For a penalty budget $\Lambda>0$, to be chosen below, take nonnegative multipliers $\lambda=(\lambda_{i,u,r})_{u\ne r}$ with $\|\lambda\|_1\le\Lambda$. Define the unchecked and checked weights by
\begin{align*}
w^0_{ik}(u;\lambda)
&=q_k\left(u+\frac{\sum_{r\ne u}(\lambda_{i,u,r}-\lambda_{i,r,u})}{f_i(u)}\right),\\
w^1_{ik}(u;\lambda)
&=q_k\left(u+\frac{\sum_{r\ne u}\lambda_{i,u,r}}{f_i(u)}\right)-c_i.
\end{align*}
At report profile $r$, use agent-item weights $\max\{w^0_{ik}(r_i;\lambda),w^1_{ik}(r_i;\lambda)\}$ to select a maximum-weight assignment and its maximizing checking decisions. Fix deterministic tie-breaking and call this rule $x_\lambda$.

The rule maximizes the penalized objective $\mathcal L(x,\lambda)=W(x)-\lambda\cdot g(x)$. Indeed, expanding the penalties gives coefficient $f(r)w^a_{ik}(r_i;\lambda)$ on $x^a_{ik}(r)$, where $f(r)=\prod_i f_i(r_i)$, so \eqref{eq:vertex} gives profile-by-profile maximization. Since an optimal BIC rule $x^*$ has $g(x^*)\le0$,
\begin{equation}\label{eq:primalBR}
W(x_\lambda)-\lambda\cdot g(x_\lambda)
\ge W(x^*)-\lambda\cdot g(x^*)\ge W^*.
\end{equation}

We also need a reference rule to restore exact incentives. Uniform assignment with full checking defines $x^{\mathrm{ref}}$, for which
\[
T_i^{\mathrm{ref}}(u)=Q/n,\qquad B_i^{\mathrm{ref}}(r)=0,\qquad
g_j(x^{\mathrm{ref}})=-Q/n
\]
for every report and constraint $j\ge1$. Thus mixing with this rule can offset positive violations. Since $W(x^{\mathrm{ref}})\ge-n$ and every feasible rule has welfare at most $Q$, the welfare cost is at most $Q+n$ per unit of mixture probability.

\noindent\textit{Step 3: Construct the lottery.}

Set the target incentive violation $\delta$, the penalty budget $\Lambda$, and the probability $\theta$ of uniform assignment with full checking to
\[
\delta=\frac{\varepsilon}{8n^2},\qquad
\Lambda=\frac{3n}{\delta},\qquad
\theta=n\delta.
\]
Let $\ell=\lceil\log_2(d+1)\rceil$ and choose the rational learning rate and number of rounds
\[
\eta=\frac{\varepsilon}{4\Lambda},\qquad
I=\left\lceil\frac{16\Lambda^2\ell}{\varepsilon^2}\right\rceil.
\]
These choices give $0<\eta\le1/2$ and
\begin{equation}\label{eq:regretbound}
\Lambda\left(\eta+\frac{\log(d+1)}{\eta I}\right)\le\varepsilon/2,
\end{equation}
where $\log$ denotes the natural logarithm.

Initialize $z_{j,1}=1$ for $j=0,\ldots,d$. At round $t$, set
\[
p_{j,t}=\frac{z_{j,t}}{\sum_{j'=0}^dz_{j',t}},\qquad
\lambda_{j,t}=\Lambda p_{j,t}\quad(j\ge1),\qquad x_t=x_{\lambda_t}.
\]
Let $F_{-i}$ denote the joint distribution of the opponents' values. For each constraint $j=(i,u,r)$, independently draw $v_{-i}^{j,t}\sim F_{-i}$, independently also of actual reports and past samples. Evaluate $x_t$ at $(u,v_{-i}^{j,t})$ and $(r,v_{-i}^{j,t})$ and set
\[
\widehat g_{j,t}
=\sum_kq_kx^0_{t,ik}(r,v_{-i}^{j,t})
-\sum_kq_k\big(x^0_{t,ik}+x^1_{t,ik}\big)(u,v_{-i}^{j,t}).
\]
Set $\widehat g_{0,t}=0$ and update all coordinates by
\[
z_{j,t+1}=z_{j,t}\big(1+\eta\widehat g_{j,t}\big).
\]
If $\mathcal F_t$ records the history before round $t$'s samples, then
\begin{equation}\label{eq:unbiased}
\widehat g_{j,t}\in[-1,1],\qquad
\E[\widehat g_{j,t}\mid\mathcal F_t]=g_j(x_t).
\end{equation}

Drawing opponents' values directly gives an unbiased estimate even when $u$ or $r$ is rare. The simulated checks incur no checking costs.

To execute the mechanism at an actual report profile, proceed as follows. With probability $\theta$, run $x^{\mathrm{ref}}$. Otherwise, draw $J$ uniformly from $\{1,\ldots,I\}$, generate rounds $1,\ldots,J-1$, and apply $x_{\lambda_J}$ to the actual reports. This is equivalent to generating all $I$ rounds and selecting one uniformly. The samples and $J$ are fresh private draws independent of actual reports, so the conditional assignment and checking probabilities in this second branch are
\[
\bar x=\frac1{I}\sum_{t=1}^{I}\E[x_t],
\]
and the implemented mechanism is $\widetilde x=(1-\theta)\bar x+\theta x^{\mathrm{ref}}$. Incentive compatibility is evaluated over this full internal lottery.

\noindent\textit{Step 4: Bound expected regret.}

\begin{lemma}[Expected regret]\label{lem:regret}
For every fixed $\lambda\ge0$ with $\|\lambda\|_1\le\Lambda$,
\[
\frac1{I}\E\left[\sum_{t=1}^{I}\lambda_t\cdot g(x_t)\right]
\ge\lambda\cdot g(\bar x)-\varepsilon/2.
\]
\end{lemma}
\begin{proof}
For any realized rewards $\rho_{j,t}$$\in[-1,1]$ with $\rho_{0,t}=0$, apply the update $z_{j,t+1}=z_{j,t}(1+\eta\rho_{j,t})$ and let $S_t=\sum_jz_{j,t}$. Then $S_{t+1}/S_t=1+\eta\sum_jp_{j,t}\rho_{j,t}$. The inequalities $z-z^2\le\log(1+z)\le z$ for $|z|\le1/2$ imply
\[
\eta\sum_t\rho_{j,t}-\eta^2I
\le\log z_{j,I+1}\le\log S_{I+1}
\le\log(d+1)+\eta\sum_t\sum_{j'}p_{j',t}\rho_{j',t}.
\]
Divide by $\eta I$, average against any fixed probability vector on the $d+1$ coordinates, and multiply by $\Lambda$. Represent $\lambda$ by probabilities $\lambda_j/\Lambda$, putting the remaining mass on coordinate $0$. For $\rho_{j,t}=\widehat g_{j,t}$, conditional unbiasedness \eqref{eq:unbiased} replaces sampled rewards by $g(x_t)$ in expectation: $\lambda_t$ is determined before the round's samples, and the comparison vector $\lambda$ is fixed. The error is at most $\varepsilon/2$ by \eqref{eq:regretbound}.
\end{proof}

\noindent\textit{Step 5: Verify incentives and welfare.}
Linearity, \eqref{eq:primalBR}, and Lemma~\ref{lem:regret} give
\[
W(\bar x)-\lambda\cdot g(\bar x)\ge W^*-\varepsilon/2
\qquad(\lambda\ge0,\ \|\lambda\|_1\le\Lambda).
\]
Set $\lambda=0$ to bound welfare, then maximize $\lambda\cdot g(\bar x)$ to bound violations. This choice of $\lambda$ is deterministic because $\bar x$ already averages over the samples. Since $W(\bar x)\le Q\le n$ and $W^*\ge-n$,
\[
W(\bar x)\ge W^*-\varepsilon/2,\qquad
\max\{0,\max_jg_j(\bar x)\}
\le\frac{2n+\varepsilon/2}{\Lambda}\le\frac{3n}{\Lambda}=\delta.
\]
The choice $\theta=n\delta$ and the bound $Q\ge1$ restore incentives for every deviation $j=1,\ldots,d$:
\[
g_j(\widetilde x)\le(1-\theta)\delta-\theta Q/n
\le\delta-\delta Q\le0.
\]
Since $Q+n\le2n$, the welfare cost of the mixture is at most $2n\theta=2n^2\delta=\varepsilon/4$. Hence
\[
W(\widetilde x)\ge W^*-\varepsilon/2-\varepsilon/4
\ge W^*-\varepsilon.
\]

The incentive inequalities hold for the implemented lottery, averaging over its simulations and its choice of round.

\noindent\textit{Step 6: Bound computation time.}
The bounds $d\le(\sum_i m_i)^2$ and $1\le Q\le n$ make $\Lambda$, $1/\eta$, and $I$ polynomial in $n$, $1/\varepsilon$, and $\log(d+1)$. Each round solves $2d$ maximum-weight assignments, and execution solves one more. All coefficients have polynomial bit length in these parameters and $L$: each reward is a difference of two elements of $\{0,q_1,\ldots,q_n\}$, and $z_{j,t}$ is a product of at most $I$ rational factors $1+\eta\widehat g_{j,t}$. The denominators $f_i(u)$ affect bit lengths but not the sample count. Assignment and deterministic tie-breaking take polynomial bit time; exact sampling of rational value probabilities, $\theta$, and $J$ takes expected polynomial time by integer rejection sampling. The input and these instructions describe the mechanism in polynomial space. Executing it at a profile takes expected time polynomial in $L$, $n$, $\sum_i m_i$, and $1/\varepsilon$. Restoring the original units gives expected welfare at least $W^*-\varepsilon H$.\qed

\subsection{Exact finite computation}\label{app:finite-computation}

We first formulate the program over value profiles, then reduce it to count profiles under symmetry, and finally describe how to implement either solution.

In the original units, the primal variables of \eqref{eq:LP} give the assignment and checking probabilities. For $P=\prod_i m_i$ profiles, the program has $2n^2P+n$ variables and $2nP+\sum_i m_i$ equality constraints, before removing redundant equalities. All coefficients, including the profile probabilities, have polynomial bit length in the rational input. An exact primal and dual solution can therefore be found in time polynomial in $n$, $P$, and the input length. The multipliers on $B_i(r)-b_i=0$ give the optimal scores $s_i(r)=r+\lambda_i(r)/f_i(r)$ as in Appendix~\ref{app:proofs}.

For i.i.d.~values $\{t_1,\ldots,t_m\}$ with probabilities $p_r=\PP(v_i=t_r)>0$ and common cost $c$, symmetry permits a program indexed by the number of reports of each value. Write $h_r$ for the number of agents reporting $t_r$ and let $\mathcal H_n$ be the set of count profiles $h=(h_1,\ldots,h_m)$, with $\pi(h)$ the probability of $h$. Then
\[
\mathcal H_n=\{h\in\mathbb Z_{\ge0}^m:\ \textstyle\sum_rh_r=n\},\qquad
|\mathcal H_n|=\binom{n+m-1}{m-1},\qquad
\pi(h)=\frac{n!}{\prod_rh_r!}\prod_rp_r^{h_r}.
\]
At count profile $h$, let $y^a_{rk}(h)\ge0$ be the expected number of agents reporting $t_r$ assigned item $k$ with checking status $a\in\{0,1\}$. The assignment constraints are
\begin{equation}\label{eq:transport}
\sum_{r,a}y^a_{rk}(h)=1\quad\text{for each }k,h,\qquad
\sum_{k,a}y^a_{rk}(h)=h_r\quad\text{for each }r,h.
\end{equation}
They imply $y^a_{rk}(h)=0$ whenever $h_r=0$. Expected aggregate unchecked quality for value $t_r$ is
\[
U_r(y)=\sum_{h\in\mathcal H_n}\pi(h)\sum_kq_ky^0_{rk}(h).
\]
The reduced LP has a free variable $b$ for the common interim unchecked quality and maximizes
\[
\sum_{h\in\mathcal H_n}\pi(h)\sum_{r,k}
\left[q_kt_r\big(y^0_{rk}(h)+y^1_{rk}(h)\big)-cy^1_{rk}(h)\right]
\]
subject to \eqref{eq:transport} and
\begin{equation}\label{eq:countB}
U_r(y)=np_rb\qquad(r=1,\ldots,m).
\end{equation}

To see that the reduction is exact, normalize an optimum by Lemma~\ref{prop:constant} and average over agent permutations. Grouping its marginals by report gives a feasible $y$ with the same welfare, since exchangeability implies $U_r(y)=np_rB(t_r)=np_rb$.
Conversely, at a profile with counts $h$, assign each value-$t_r$ agent the marginals
\[
x^a_{ik}(v)=y^a_{rk}(h)/h_r.
\]
The denominator is positive for every agent present. Equation~\eqref{eq:transport} makes the total assignment matrix doubly stochastic, and \eqref{eq:countB} gives $B(t_r)=U_r(y)/(np_r)=b$. Appendix~\ref{app:mechanisms} implements these marginals, yielding a BIC mechanism with the reduced objective as welfare. The reduced LP therefore has value $W^*$.

It has $2mn|\mathcal H_n|+1$ variables and $(n+m)|\mathcal H_n|+m$ displayed equality constraints. For fixed $m$, both the profile count and the bit lengths of the multinomial probabilities are polynomial in $n$ and the input length. Its dual multipliers $\gamma_r$ on $U_r-np_rb=0$ satisfy $\sum_rp_r\gamma_r=0$ and give common scores $s(t_r)=t_r+\gamma_r$.

For either program, implement the resulting marginals as in Appendix~\ref{app:mechanisms}. Each subtraction removes a positive entry, so the decomposition uses at most $n^2$ matchings. A deterministic matching algorithm on the positive entries suffices at each step. Subtraction preserves a common denominator for rational input entries, giving polynomial bit complexity. Equality in \eqref{eq:identity} ensures that the assignments and checking decisions drawn with positive probability maximize weight for the recovered scores.

\end{document}